\documentclass[conference]{IEEEtran}
\IEEEoverridecommandlockouts

\usepackage{cite}
\usepackage{amsmath,amssymb,amsfonts}
\usepackage{algorithm}
\usepackage{algorithmic}
\usepackage{graphicx}
\usepackage{multirow}
\graphicspath{{figures_new/}}
\usepackage{textcomp}
\usepackage{xcolor}
\usepackage{colortbl}
\usepackage{booktabs}
\usepackage{threeparttable}
\usepackage{fontspec}
\usepackage[unicode,hidelinks,bookmarksopen=true,bookmarksnumbered=true,pdfpagemode=UseOutlines]{hyperref}
\def\BibTeX{{\rm B\kern-.05em{\sc i\kern-.025em b}\kern-.08em
    T\kern-.1667em\lower.7ex\hbox{E}\kern-.125emX}}
\newcommand{\sd}[2]{#1{\tiny$\pm$#2}}
\newcommand{\sdlt}[2]{#1{\tiny#2}}
\definecolor{tableheader}{RGB}{242, 244, 248}
\definecolor{gsdhighlight}{RGB}{237, 244, 249}
\definecolor{toprank}{RGB}{232, 245, 233}

\begin{document}

\title{GRADE: Relevance-Aligned Grassmannian Subspace Compression for Dense Retrieval
}

\author{\IEEEauthorblockN{Jing Miao\textsuperscript{1},
    Yuren~Mao\textsuperscript{1},
    Yunjun Gao\textsuperscript{1},
    Yaobo Liang\textsuperscript{2},
    and Ying Zhang\textsuperscript{3}}
  \IEEEauthorblockA{\textsuperscript{1}\textit{School of Software Technology, Zhejiang University}, Hangzhou, China\\
    \textsuperscript{2}\textit{Microsoft Research Asia}, Beijing, China\\
    \textsuperscript{3}\textit{Laboratory for Statistical Monitoring and Intelligent Governance of Common Prosperity},\\
    \textit{Zhejiang Gongshang University}, Hangzhou, China\\
    \{jingmiao, yuren.mao, gaoyj\}@zju.edu.cn,\ yalia@microsoft.com,\ ying.zhang@zjgsu.edu.cn}
}

\maketitle

\begin{abstract}
Post-hoc dimensionality reduction is vital for industrial applications. It cuts peak memory and speeds up search on precomputed embeddings without retraining encoders.
However, existing post-hoc methods either break direction meanings through nonlinear compression or still keep noisy linear directions that hurt ranking when only a few dimensions remain.
To address these limitations, we introduce a \underline{G}rassmannian \underline{R}etrieval-\underline{A}ligned \underline{D}imensionality Reduction of \underline{E}mbeddings framework, called GRADE.
GRADE learns a $k$-dimensional subspace on the Grassmann manifold under a multi-positive contrastive loss. It optimizes this subspace via horizontal tangent updates and signed QR retraction. Offline, the resulting orthogonal projection compresses candidate embeddings into a shared $k$-dimensional index. Online, query projection adds only one matrix-vector product before search.
Across five datasets, the cosine variant GRADE-cos surpasses all compression baselines in mean nDCG@10 on three encoders at $k=64$ under $12\times$ to $16\times$ reduction. On the large-scale MS MARCO dataset, GRADE-cos meets $98\%$ DEV retention at $k=256$, half the width of competing methods. Against Full, it cuts peak memory by over $72\%$, with up to $3.2\times$ faster offline builds alongside $3.8\times$ speedups in throughput and batch P95 latency.
\end{abstract}


\section{Introduction}
\label{sec:introduction}
Dense retrieval is widely used in industrial applications such as semantic search, recommendation, and retrieval-augmented generation~\cite{huang2020facebooksearch, ying2018pinsage, lewis2020rag}. 
In production, these systems encode candidate items into $D$-dimensional embeddings, where $D$ is typically large. 
Across pools of millions or billions of items, this high dimensionality strains both memory capacity and query execution. 
To meet strict latency requirements, retrieval engines generally keep all embeddings resident in DRAM. 
Because memory footprints scale with $D$, maintaining these vectors places heavy pressure on production infrastructure. 
Moreover, each query must read all $D$ dimensions across numerous candidates. Under heavy traffic, these accesses impose substantial memory bandwidth and computational overhead. 
Consequently, a large $D$ inflates serving costs and constrains query throughput, creating severe bottlenecks for industrial deployment.

\begin{figure}[t]
\centering
\includegraphics[width=\columnwidth]{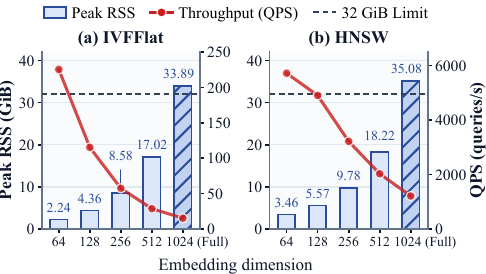}
\caption{Peak resident set size (RSS) and queries per second (QPS) across varying embedding widths on MS MARCO for (a) IVFFlat and (b) HNSW.}
\label{fig:rss_qps}
\end{figure}

A direct way to alleviate these bottlenecks is to reduce the embedding dimension $D$. To quantify the system gains, we truncate Qwen3-Embedding-0.6B~\cite{zhang2025qwen3embedding} embeddings to their first $D$ coordinates and index the 8.84M passages of Microsoft's MS MARCO~\cite{bajaj2016msmarco}. As shown in Fig.~\ref{fig:rss_qps}, shrinking $D$ steadily lowers peak resident set size (RSS) and raises queries per second (QPS) for both IVFFlat~\cite{johnson2019faiss} and HNSW~\cite{malkov2020hnsw}. At $D=1024$, peak RSS reaches 33.89 and 35.08 GiB, respectively, exceeding a 32 GiB memory budget in both cases. At 64 dimensions, peak RSS falls by 93.4\% and 90.1\%, and QPS reaches $14.8\times$ and $4.7\times$ the corresponding full-width rates. However, naively truncating dimensions degrades fine-grained ranking signals. Industrial deployment thus requires compression methods that preserve ranking quality at compact widths.

To achieve this goal, existing dimensionality reduction methods follow either in-training or post-hoc paradigms. In-training approaches supervise nested prefixes during model training~\cite{kusupati2022matryoshka,ICLR2025_60dc2655,zhuang2026starbucksv2,huy-etal-2026-mipic}. However, they incur heavy compute costs and cannot be applied to black-box embedding APIs. By contrast, post-hoc methods directly compress precomputed embeddings without encoder access or retraining.

Within the post-hoc paradigm, existing methods rely on either nonlinear transformations or explicit linear subspace projections. Nonlinear methods~\cite{liu2022conae,yoon2024searchadaptor,yoon-etal-2024-matryoshka,zhao2026diveembeddingcompressionselflimiting} map frozen embeddings into a new latent space using multi-layer or residual networks. However, their nonlinear activations bend the original embedding space unevenly and break the meaning of each output direction. As a result, we cannot easily analyze what information stays, what gets lost, and how this changes the final ranking.

In contrast, explicit linear subspace methods project embeddings onto directions within the original space via coordinate selection~\cite{faggioli2024dime,derasmo2025eclipse,wu2026lts}, unsupervised statistics~\cite{jolliffe2002pca,li2026spectral}, or supervised nested rotations~\cite{yang2026adawidth}. At low dimensions, however, none of these strategies jointly optimizes the entire retained subspace for ranking at a single target width. Instead, they select coordinates individually, prioritize corpus variance without using relevance labels, or optimize multiple prefix widths jointly.

\begin{figure}[t]
\centering
\includegraphics[width=0.87\columnwidth]{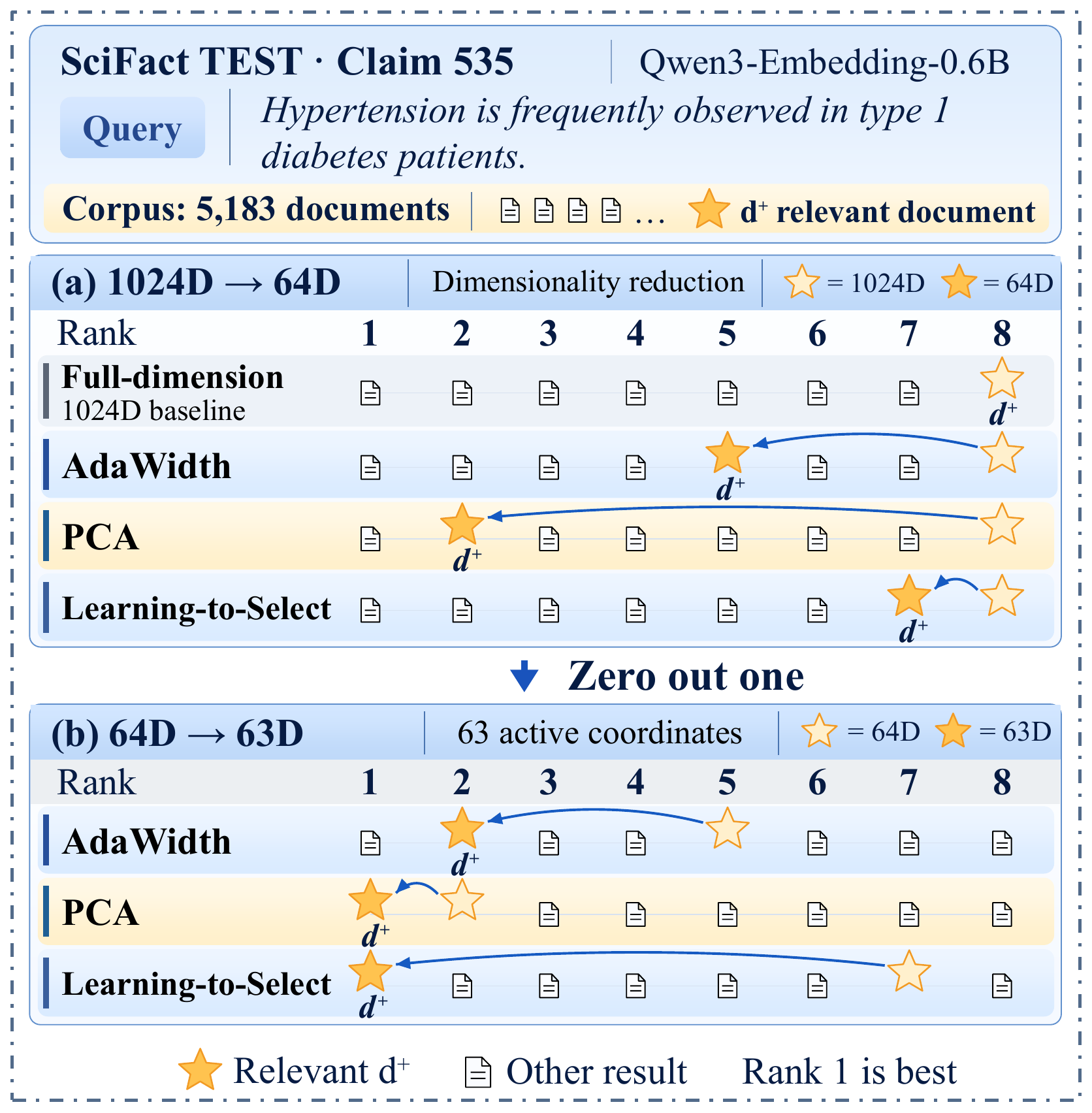}
\caption{Rank of the relevant document $d^{+}$ for a SciFact claim with Qwen3-Embedding-0.6B across (a) compression to 64 dimensions and (b) zeroing one coordinate.}
\label{fig:intro-case}
\end{figure}

To illustrate this limitation, we evaluate one representative method from each linear strategy on SciFact~\cite{wadden2020scifact} using Qwen3-Embedding-0.6B. Specifically, Fig.~\ref{fig:intro-case} tracks the rank of the relevant document $d^{+}$ for Learning-to-Select~\cite{wu2026lts}, Principal Component Analysis (PCA)~\cite{jolliffe2002pca} and AdaWidth~\cite{yang2026adawidth}. As shown in Fig.~\ref{fig:intro-case}(a), although compressing 1024-dimensional embeddings to 64 dimensions improves the rank of $d^{+}$ across all three methods, none ranks it first. Moreover, zeroing out a single coordinate and reranking with the remaining 63 dimensions in Fig.~\ref{fig:intro-case}(b) further improves the rank of $d^{+}$ for all three baselines. This result suggests that the retained subspaces still contain directions that negatively affect retrieval.

Overall, current post-hoc paradigms leave a clear gap. Nonlinear transformations bend the space unevenly and break the meaning of each output direction. Meanwhile, existing linear methods still keep noisy directions that hurt ranking when we can only keep very few dimensions. To fill this gap, we need a targeted way to build the subspace. Specifically, the transformation must remain strictly inside a clear linear subspace while optimizing all $k$ directions together purely for ranking relevance.

\begin{figure*}[t]
\centering
\includegraphics[width=0.93\textwidth]{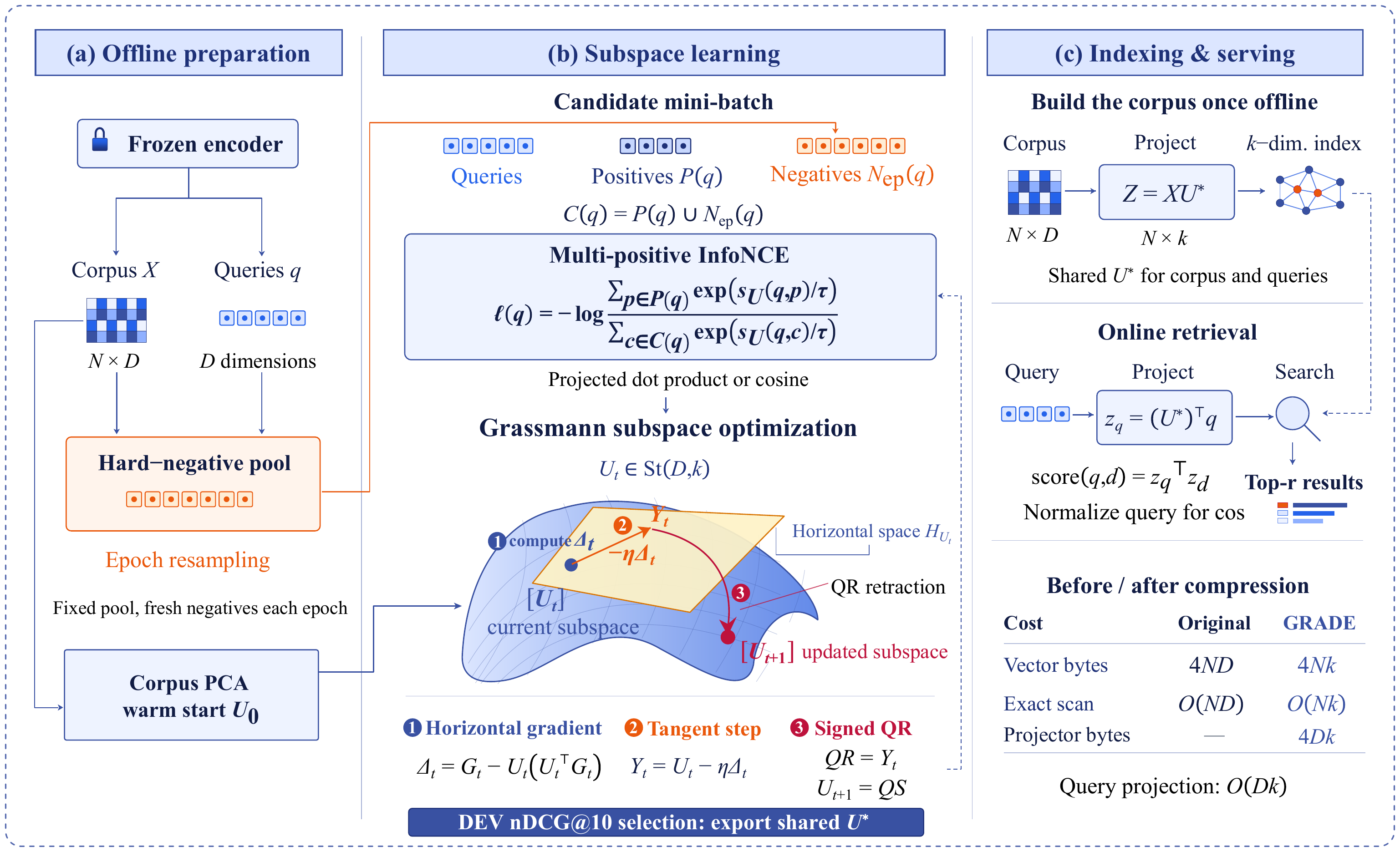}
\caption{The GRADE pipeline consists of (a) hard-negative mining and PCA initialization, (b) Grassmann subspace learning, and (c) offline indexing and online query projection.}
\label{fig:pipeline}
\end{figure*}

We therefore introduce a \underline{G}rassmannian \underline{R}etrieval-\underline{A}ligned \underline{D}imensionality Reduction of \underline{E}mbeddings framework, called GRADE.
Fig.~\ref{fig:pipeline} illustrates this post-hoc compression pipeline. Keeping the encoder frozen, GRADE optimizes a $k$-dimensional subspace on the Grassmann manifold~\cite{edelman1998geometry,absil2008optimization} using our multi-positive extension of InfoNCE~\cite{oord2018cpc}. Projected inner-product and cosine similarities remain invariant to basis rotations within this subspace. Horizontal tangent updates and signed QR retraction can thus optimize the subspace directly under either metric. We accordingly train \textbf{GRADE-dot} and \textbf{GRADE-cos} for inner-product and cosine scoring, respectively. Offline, the learned orthonormal basis compresses the corpus into a contiguous $4Nk$-byte FP32 array for indexing. Online, search requires only a single matrix-vector product per query, plus normalization under cosine scoring.

To validate ranking quality, we evaluate GRADE across five datasets and three frozen encoders. With a $12\times$ to $16\times$ dimensionality reduction at $k=64$, GRADE-cos achieves the highest mean nDCG@10 among the evaluated compression methods on every backbone. It surpasses the strongest training-free method by +0.0352 to +0.1198 using a single offline-compressed index. Moreover, GRADE-cos matches or exceeds uncompressed retrieval in 7 of the 15 dataset-encoder pairs at $k=64$. At $k=128$, it surpasses uncompressed retrieval in mean nDCG@10 on all three encoders, showing that single-width subspace optimization effectively filters out task-irrelevant noise.

Turning from retrieval accuracy to system efficiency, we evaluate GRADE at $k=128$ using Qwen3-Embedding-0.6B, following the protocol described in Section~\ref{sec:impl}. Table~\ref{tab:system-tradeoff}
summarizes the results on IVFFlat and HNSW across three production-scale workloads: Microsoft's MS MARCO, Alibaba's e-commerce dataset SSPR~\cite{chen2023esspr}, and the Chinese web ranking dataset T\textsuperscript{2}Ranking released by Tsinghua University and Tencent~\cite{xie2023t2ranking}.
Across all workloads and indexes, both GRADE variants consistently reduce peak RSS and substantially increase query throughput. Specifically, on MS MARCO with IVFFlat, GRADE-cos cuts peak RSS by $87.1\%$ and boosts QPS by $6.17\times$, while retaining $95.32\%$ of full-dimensional nDCG@10.

On MS MARCO, GRADE-cos meets the stricter $98\%$ DEV retention target at $k=256$, half the width required by competing compressed baselines. Compared with Full, GRADE-cos reduces peak RSS by over $72\%$ and speeds up offline index construction by $2.0\times$ to $3.2\times$. For both throughput and batch P95 latency, GRADE-cos achieves a $1.2\times$ speedup over Full on HNSW and a $3.8\times$ speedup on IVFFlat.

\begin{table*}[t]
\centering
\begin{threeparttable}
\caption{Efficiency and accuracy of GRADE at $k=128$ on Qwen3-Embedding-0.6B across MS MARCO, SSPR, and T\textsuperscript{2}Ranking with IVFFlat and HNSW.}
\label{tab:system-tradeoff}
\footnotesize
\definecolor{gainblue}{HTML}{0072B2}
\definecolor{lossorange}{HTML}{C85A00}
\newcommand{\gain}[1]{{\fontsize{6pt}{8pt}\selectfont\color{teal!75!black}(#1)}}
\newcommand{\loss}[1]{{\fontsize{6pt}{8pt}\selectfont\color{red!65!black}(#1)}}
\newcommand{\annsdstyle}{\fontsize{7pt}{9pt}\selectfont\color{black!72}}
\newcommand{\annpm}{{\annsdstyle\,$\pm$\kern0.6pt}}
\newcommand{\ds}[2]{\begin{tabular}[c]{@{}l@{}}\textbf{#1}\\[-1pt]{\scriptsize\color{black!55}#2}\end{tabular}}
\newcommand{\hdr}[3]{\multicolumn{#1}{c}{\begin{tabular}[t]{@{}c@{}}#2\\[-1.5pt]{\scriptsize\color{black!55}#3}\end{tabular}}}
\setlength{\tabcolsep}{2.7pt}
\renewcommand{\arraystretch}{1.25}
\setlength{\aboverulesep}{0pt}
\setlength{\belowrulesep}{0pt}
\begin{tabular}{ll<{\hspace{1.2pt}}
  >{\small}r@{\annpm}>{\annsdstyle}l!{\hspace{1.2pt}}>{\small}r
  @{\hspace{7.5pt}} >{\small}r!{\hspace{1.2pt}}>{\small}r@{\annpm}>{\annsdstyle}l@{\hspace{3pt}}l!{\hspace{1.2pt}}>{\small}r@{\hspace{2.5pt}}l
  @{\hspace{7.5pt}} >{\small}r!{\hspace{1.2pt}}>{\small}r@{\annpm}>{\annsdstyle}l@{\hspace{3pt}}l!{\hspace{1.2pt}}>{\small}r@{\hspace{2.5pt}}l}
\toprule
\rowcolor{tableheader}
 & & \multicolumn{3}{c}{\textbf{Full}} & \multicolumn{6}{c}{\textbf{GRADE-cos}} & \multicolumn{6}{c}{\textbf{GRADE-dot}} \\
\multispan{2}{\color{tableheader}\leaders\hrule height\cmidrulewidth\hfill\kern0pt}\cr
\noalign{\vskip-\cmidrulewidth}
\cmidrule{3-5}\cmidrule{6-11}\cmidrule{12-17}
\rowcolor{tableheader}
\multirow{-2}{*}[-5pt]{\textbf{Workload}} & \multirow{-2}{*}[-5pt]{\textbf{Index}}
 & \hdr{2}{QPS $\uparrow$}{(queries/s)} & \hdr{1}{RSS $\downarrow$}{(GiB)}
 & \hdr{1}{Ret. $\uparrow$}{(\%)} & \hdr{3}{QPS $\uparrow$}{(queries/s)} & \hdr{2}{RSS $\downarrow$}{(GiB)}
 & \hdr{1}{Ret. $\uparrow$}{(\%)} & \hdr{3}{QPS $\uparrow$}{(queries/s)} & \hdr{2}{RSS $\downarrow$}{(GiB)} \\
\midrule
\multirow{2}{*}{\ds{MS MARCO}{English passages}}
 & IVFFlat & 15.24 & 0.02 & 33.89 & 95.32 & 94.02 & 0.75 & \gain{6.17${\times}$} & 4.36 & \gain{$-$87\%} & 89.54 & 109.77 & 0.32 & \gain{7.20${\times}$} & 4.36 & \gain{$-$87\%} \\
 & HNSW & 1,209.87 & 59.28 & 35.08 & 95.79 & 2,248.33 & 60.26 & \gain{1.86${\times}$} & 5.57 & \gain{$-$84\%} & 89.08 & 2,322.12 & 32.09 & \gain{1.92${\times}$} & 5.57 & \gain{$-$84\%} \\
\midrule
\multirow{2}{*}{\ds{SSPR}{Same-style products}}
 & IVFFlat & 282.22 & 0.19 & 24.93 & 94.92 & 1,540.73 & 36.26 & \gain{5.46${\times}$} & 3.23 & \gain{$-$87\%} & 88.86 & 1,476.22 & 32.81 & \gain{5.23${\times}$} & 3.23 & \gain{$-$87\%} \\
 & HNSW & 3,676.18 & 86.80 & 25.79 & 96.13 & 5,658.75 & 47.43 & \gain{1.54${\times}$} & 4.12 & \gain{$-$84\%} & 89.46 & 5,355.49 & 126.13 & \gain{1.46${\times}$} & 4.12 & \gain{$-$84\%} \\
\midrule
\multirow{2}{*}{\ds{T$^2$Ranking}{Chinese web passages}}
 & IVFFlat & 106.97 & 0.38 & 8.95 & 95.35 & 654.40 & 1.01 & \gain{6.12${\times}$} & 1.25 & \gain{$-$86\%} & 90.83 & 639.89 & 1.74 & \gain{5.98${\times}$} & 1.25 & \gain{$-$86\%} \\
 & HNSW & 1,972.12 & 44.69 & 9.25 & 95.32 & 2,924.94 & 29.00 & \gain{1.48${\times}$} & 1.56 & \gain{$-$83\%} & 90.57 & 3,011.45 & 27.20 & \gain{1.53${\times}$} & 1.56 & \gain{$-$83\%} \\
\bottomrule
\end{tabular}
\begin{tablenotes}[flushleft]
\footnotesize
\item[] Values in parentheses indicate changes relative to the 1024-dimensional baseline, and \textit{Ret.} denotes test nDCG@10 retention. Baseline test nDCG@10 scores for IVFFlat and HNSW are 0.3773 and 0.3761 on MS MARCO, 0.3039 and 0.3017 on SSPR, and 0.4706 and 0.4726 on T\textsuperscript{2}Ranking.
\end{tablenotes}
\end{threeparttable}
\end{table*}

Our main contributions are as follows:
\begin{itemize}
    \item \emph{Relevance-guided subspace formulation.} We formulate fixed-dimension post-hoc compression of frozen embeddings as subspace learning on the Grassmann manifold. Invariance to basis rotations within the subspace directs relevance supervision onto the retained subspace itself, while orthogonal projection provides exact additive score attribution between retained and discarded subspaces.
    \item \emph{Offline manifold optimization for shared indexing.} We learn a shared orthonormal basis via horizontal tangent projection and signed QR retraction under a multi-positive contrastive objective. We use the basis to project the corpus once offline for indexing and to project each online query with one matrix-vector product.
    \item \emph{Retrieval effectiveness and system efficiency.} Across encoders and benchmarks, GRADE outperforms compression baselines and matches or exceeds uncompressed accuracy under substantial dimension reduction. On IVFFlat and HNSW indexes, it also lowers memory usage while improving throughput and P95 latency.
\end{itemize}

\section{Related Work}
\label{sec:related}
Following the distinction in Section~\ref{sec:introduction}, we review in-training dimension reduction and post-hoc compression of frozen embeddings. Within post-hoc compression, we contrast nonlinear adapters with explicit linear subspaces derived from coordinate selection, corpus statistics, or nested relevance supervision.

\subsection{In-Training Dimension Reduction}
\label{sec:rw-training}
Matryoshka Representation Learning (MRL)~\cite{kusupati2022matryoshka} trains an encoder with task losses over nested prefix widths $k_1<\cdots<k_m\le D$, allowing its embeddings to serve multiple memory budgets through prefix truncation. Subsequent work extends this supervision to Transformer depth as well as embedding width~\cite{ICLR2025_60dc2655,zhuang2026starbucksv2}. Distillation-based variants improve compact representations through intra-relational alignment and progressive information chaining in MIPIC~\cite{huy-etal-2026-mipic}. These methods shape the encoder's output during training or fine-tuning. GRADE instead learns a compression map from precomputed embeddings, supporting frozen encoders, including those accessed through black-box APIs.

\subsection{Post-Hoc Nonlinear Transformations}
\label{sec:rw-learned}
Nonlinear compressors learn a new latent representation over frozen embeddings. Following residual customization in Search-Adaptor~\cite{yoon2024searchadaptor}, Matryoshka-Adaptor~\cite{yoon-etal-2024-matryoshka} learns a residual map whose output can be truncated at multiple prefix widths. Its supervised variant adds a relevance-weighted pairwise ranking loss across those widths. DIVE~\cite{zhao2026diveembeddingcompressionselflimiting} combines a residual compression adapter with a self-limiting hinge loss, geometry distillation, and contrastive learning across implicit coordinate views. These transformations can exploit nonlinear structure, but their output coordinates generally do not correspond to a shared set of retained directions in the original embedding space. GRADE instead applies the same orthogonal projection to queries and documents. The retained and discarded components are orthogonal, so the full-space dot score splits exactly into the compressed dot score and the inner product of the discarded components, as shown by the orthogonal score decomposition in Eq.~\eqref{eq:score-decomposition}. GRADE uses relevance supervision to select the retained subspace based on how well its scores separate relevant passages from competing candidates.

\subsection{Post-Hoc Explicit Linear Subspace Methods}
\label{sec:rw-static}
Explicit linear methods construct a low-dimensional subspace of the original embedding space. They differ in how they determine its directions: selecting original coordinate axes, deriving directions from corpus statistics, or learning a rotation with nested relevance supervision.

\emph{Coordinate selection.} Methods in this family construct a subspace from a subset of the original coordinate axes. Specifically, prefix truncation retains the first $k$ coordinates, while Query-norm selects the $k$ largest query-coordinate magnitudes $|q_i|$. DIME~\cite{faggioli2024dime} estimates query-specific coordinate importance, with one variant using pseudo-relevance feedback. ECLIPSE~\cite{derasmo2025eclipse} also uses pseudo-irrelevance feedback. Learning-to-Select~\cite{wu2026lts} trains a query-conditioned predictor by minimizing KL divergence to a coordinate-importance distribution derived from relevance labels and full-dimensional embeddings. At inference, it retains the $k$ highest-scoring coordinates for each query. These methods make the selected axes explicit, but restrict the search to coordinate-aligned subspaces. Coordinate importance also does not establish how well the retained directions work together for ranking. Query-dependent masks further require access to different document coordinates for different queries, so they do not directly yield one shared $k$-dimensional corpus index. GRADE jointly learns directions that combine original coordinates and exports a common projection for queries and documents.

\emph{Corpus-statistics projections.} Rather than selecting existing coordinates, statistical methods extract new projection directions from corpus statistics. For instance, Principal Component Analysis (PCA)~\cite{jolliffe2002pca} retains the top-$k$ covariance eigenvectors to maximize preserved variance. Spectral Tempering (SpecTemp)~\cite{li2026spectral} additionally rescales projected coordinates through a width-dependent power law over eigenvalues to balance dominant variance and anisotropy. While both methods combine coordinates into a shared linear projection, their unsupervised statistical criteria do not directly optimize query-document relevance. At low target dimensions, high variance need not identify the directions that separate relevant documents from competing candidates. In contrast, GRADE uses relevance supervision to learn a subspace directly optimized for this separation.

\emph{Supervised nested rotations.} Moving beyond unsupervised statistics, AdaWidth~\cite{yang2026adawidth} learns a global $D\times D$ orthogonal rotation under relevance supervision at multiple nested widths, together with a query-adaptive router. It also aligns prefix scores with frozen full-dimension scores. A fixed prefix of the learned rotation can form a shared linear subspace for standard indexing. However, its objective balances relevance across multiple widths with preserving full-space similarities, which can leave directions in a fixed prefix that hurt ranking as shown in Fig.~\ref{fig:intro-case}(b). GRADE instead jointly optimizes all $k$ retained directions at a single target width, using a contrastive loss that ranks relevant documents above competing candidates.

\section{Preliminaries}
\label{sec:preliminaries}

\subsection{Problem Formulation}
\label{sec:problem}

We consider post-hoc dimensionality reduction for dense retrieval over a corpus $\mathcal{D}$ of $N$ passages. A frozen pretrained encoder maps queries and passages into a shared $D$-dimensional space, producing precomputed passage embeddings $X=[d_1,\dots,d_N]^{\top}\in\mathbb{R}^{N\times D}$ and query embeddings $q\in\mathbb{R}^D$. For each query $q$, we rank passages in the ambient space by $s(q,d)=q^{\top}d$. Given $X$, a training query set $\mathcal{Q}$ with nonempty relevance sets $\mathcal{P}(q)\subseteq\mathcal{D}$, and a target width $1\leq k<D$, we learn a shared orthonormal basis $U\in\mathbb{R}^{D\times k}$ without updating the encoder or re-encoding the corpus. Both queries and passages use the same linear compressor:
\[
g_U(x)=U^{\top}x,\qquad U^{\top}U=I_k.
\]
For any embedding $x$, let $z_x=g_U(x)$ denote its compressed representation. We consider two scoring rules in the retained space, the projected inner product and cosine similarity:
\begin{equation}
\begin{aligned}
s_U^{\mathrm{dot}}(q,d) &= z_q^{\top}z_d, \\
s_U^{\mathrm{cos}}(q,d) &= \frac{z_q^{\top}z_d}{\|z_q\|_2\,\|z_d\|_2}.
\end{aligned}
\label{eq:scores}
\end{equation}
For cosine scoring, we assume $\|z_q\|_2>0$ and $\|z_d\|_2>0$ for the query--passage pairs being scored. For a chosen scoring rule $s_U$, the learning objective is to maximize empirical ranking quality on $\mathcal{Q}$, measured by a metric $\mathcal{M}$ such as $\mathrm{nDCG}@10$:
\begin{equation}
\max_{\substack{U\in\mathbb{R}^{D\times k}\\ U^{\top}U=I_k}}\;\frac{1}{|\mathcal{Q}|}\sum_{q\in\mathcal{Q}}\mathcal{M}\!\left(\operatorname*{rank}_{d\in\mathcal{D}}s_U(q,d),\,\mathcal{P}(q)\right),
\label{eq:problem-obj}
\end{equation}
where $\operatorname*{rank}_{d\in\mathcal{D}}$ orders the full corpus by decreasing score. To optimize the ranking objective in Eq.~\eqref{eq:problem-obj}, we use a differentiable contrastive surrogate introduced in Section~\ref{sec:method}.

\subsection{Grassmann Manifolds}
\label{sec:manifold}

\emph{Subspaces and orthonormal representations.}
The Grassmann manifold $\mathrm{Gr}(k,D)$ is the smooth manifold of all $k$-dimensional linear subspaces of $\mathbb{R}^D$. Each subspace can be represented by an orthonormal basis $U\in\mathbb{R}^{D\times k}$ with $U^{\top}U=I_k$. These basis matrices form the Stiefel manifold $\mathrm{St}(D,k)=\{U\in\mathbb{R}^{D\times k}:U^{\top}U=I_k\}$, the feasible set in Eq.~\eqref{eq:problem-obj}. Bases $U$ and $UR$ represent the same subspace for any $R\in\mathrm{O}(k)=\{R\in\mathbb{R}^{k\times k}:R^{\top}R=I_k\}$. Thus, $\mathrm{Gr}(k,D)\cong\mathrm{St}(D,k)/\mathrm{O}(k)$: each point is an equivalence class $[U]=\{UR:R\in\mathrm{O}(k)\}$, identified with $\mathrm{col}(U)$ and its orthogonal projector $P_U=UU^{\top}$. Removing this basis freedom reduces the dimension from $Dk-k(k+1)/2$ for $\mathrm{St}(D,k)$ to $k(D-k)$ for $\mathrm{Gr}(k,D)$~\cite{edelman1998geometry}.

\emph{Riemannian structure.}
At $[U]\in\mathrm{Gr}(k,D)$, tangent vectors are represented in the horizontal space $\mathcal{H}_U=\{\Delta\in\mathbb{R}^{D\times k}:U^{\top}\Delta=0\}$. The condition $U^{\top}\Delta=0$ excludes infinitesimal rotations within the current subspace, retaining directions that change the subspace itself. The standard Grassmann metric is the Frobenius inner product $g_{[U]}(\Delta_1,\Delta_2)=\operatorname{tr}(\Delta_1^{\top}\Delta_2)$. It is invariant under $U\mapsto UR$ and $\Delta_i\mapsto\Delta_iR$, so lengths and angles are independent of the basis representation~\cite{edelman1998geometry,absil2008optimization}.

\emph{Gradient and retraction.}
For a smooth function $f:\mathrm{St}(D,k)\to\mathbb{R}$ satisfying $f(UR)=f(U)$ for every $R\in\mathrm{O}(k)$, $f$ induces a function on $\mathrm{Gr}(k,D)$. Under the metric above, its Riemannian gradient is represented by the projection of the Euclidean gradient $G=\nabla_U f(U)$ onto $\mathcal{H}_U$:
\begin{equation}
\mathrm{grad}\,f(U) = (I_D - UU^{\top})G = G - U(U^{\top}G).
\label{eq:riemannian-grad}
\end{equation}
This projection removes the component $U(U^{\top}G)$ along the current subspace. A descent step $U-\eta\,\mathrm{grad}\,f(U)$ with step size $\eta>0$ generally leaves the orthonormality constraint; thin QR restores an orthonormal basis whose column space defines a retraction on $\mathrm{Gr}(k,D)$~\cite{absil2008optimization}.

\section{Method}
\label{sec:method}

Building on the problem formulation in Section~\ref{sec:preliminaries}, GRADE learns a $k$-dimensional subspace over frozen embeddings. We present the overall pipeline and its geometric modeling in Sections~\ref{sec:overview} and~\ref{sec:modeling}, and detail offline preparation, manifold optimization, online serving, and wide-subspace acceleration in Sections~\ref{sec:prep} to~\ref{sec:complement}.

\subsection{Overview of GRADE}
\label{sec:overview}

To solve the fixed-dimension compression problem in Section~\ref{sec:problem} over frozen embeddings, GRADE learns a shared $k$-dimensional subspace on the Grassmann manifold $\mathrm{Gr}(k,D)$, represented by an orthonormal basis $U\in\mathrm{St}(D,k)$. We establish the geometric validity of this formulation in Section~\ref{sec:modeling}. Scoring with projected inner products in Eq.~\eqref{eq:scores} defines \textbf{GRADE-dot}, whereas scoring with projected cosine similarity defines \textbf{GRADE-cos}.

Both variants follow the three-stage pipeline in Fig.~\ref{fig:pipeline}. First, offline preparation in Section~\ref{sec:prep} builds a shared corpus-PCA initial basis and static hard-negative pools from the frozen embeddings. Second, Grassmann subspace learning in Section~\ref{sec:objective} trains each variant separately under its own multi-positive InfoNCE objective and exports its DEV-optimal basis $U^{\star}$. Third, indexing and serving in Section~\ref{sec:cost} apply each variant's $U^{\star}$ to compress the corpus once offline and project queries online for $k$-dimensional search.

\subsection{Grassmann Modeling of Dense Retrieval}
\label{sec:modeling}

Building on the pipeline in Section~\ref{sec:overview}, we first justify formulating the compression problem on $\mathrm{Gr}(k,D)$ and then examine how subspace selection affects ranking behavior.

\emph{Basis-rotation invariance of retrieval scoring.}
Constraining $U$ to have orthonormal columns avoids arbitrary coordinate scaling and places $U$ on the Stiefel manifold $\mathrm{St}(D,k)$. Using the orthogonal projector $P_U$ defined in Section~\ref{sec:manifold}, we can express the compressed inner product and squared norm as $z_q^{\top}z_d=q^{\top}P_Ud$ and $\|z_x\|_2^2=x^{\top}P_Ux$. Both scoring rules in Eq.~\eqref{eq:scores} therefore depend on $U$ solely through $P_U$. Because every basis in the equivalence class $[U]$ induces the same projector, both scores remain unchanged under $U\mapsto UR$ for any $R\in\mathrm{O}(k)$. Any smooth ranking objective built from these scores thus satisfies $f(UR)=f(U)$ without introducing axis-dependent penalties. Modeling the problem on $\mathrm{Gr}(k,D)$ quotients out these score-invariant basis rotations and updates the subspace $[U]$ directly via the Riemannian gradient in Eq.~\eqref{eq:riemannian-grad}.

\emph{Orthogonal score decomposition.}
Let $P_U^{\perp}=I_D-P_U$ denote the complementary projector and $r_x=P_U^{\perp}x$ the discarded residual of an embedding $x$. Orthogonality between the retained component $P_Ux$ and the residual gives the full-score decomposition
\begin{equation}
q^{\top}d=q^{\top}P_Ud+r_q^{\top}r_d.
\label{eq:score-decomposition}
\end{equation}
By Eq.~\eqref{eq:score-decomposition}, projected dot scoring removes the exact complement interaction $r_q^{\top}r_d$ from the full dot score. Nonlinear compression generally lacks this clean residual attribution. Projected cosine scoring builds on the same subspace by additionally normalizing the retained vectors. Crucially, $r_q^{\top}r_d$ can favor either relevant or non-relevant passages, so discarding it shifts passage rankings. Corpus variance alone, as maximized by PCA, is blind to this relevance effect. Relevance supervision instead guides subspace selection to separate positives from competing passages, directly addressing the interference in Fig.~\ref{fig:intro-case}.

\subsection{Offline Preparation}
\label{sec:prep}

Stage~1 in Fig.~\ref{fig:pipeline}(a) prepares two offline inputs from the frozen embeddings before manifold optimization: per-query hard-negative pools for contrastive supervision and a corpus-PCA subspace for warm-start initialization. First, GRADE constructs a static hard-negative pool $\mathcal{H}(q)\subseteq\mathcal{D}$ for every training query $q\in\mathcal{Q}$ by ranking the frozen corpus under exact ambient similarity $q^{\top}d$ and retaining the top documents after excluding ground-truth positives $\mathcal{P}(q)$. In parallel, GRADE computes the principal directions of the document corpus to warm-start the subspace prior to contrastive updates. Let $V\in\mathrm{O}(D)$ stack the eigenvectors of the centered corpus covariance matrix in descending eigenvalue order. Following Fig.~\ref{fig:pipeline}(a), GRADE initializes the retained basis $U_0=V_{:,1:k}\in\mathrm{St}(D,k)$ with the leading $k$ eigenvectors to span the initial top-$k$ PCA subspace $[U_0]$ for uncentered projection in Eq.~\eqref{eq:scores}.

\subsection{Grassmann Subspace Learning}
\label{sec:objective}
\label{sec:optimization}

Algorithm~\ref{alg:training} summarizes Stage~2 of Fig.~\ref{fig:pipeline}(b) for the direct regime. Starting from the PCA basis $U_0$, GRADE trains for $T$ epochs. In each epoch, it samples a set $\mathcal{N}(q)$ of $n$ hard negatives from $\mathcal{H}(q)$ for each training query to form $\mathcal{C}(q)=\mathcal{P}(q)\cup\mathcal{N}(q)$. It then partitions $\mathcal{Q}$ into mini-batches $\{\mathcal{Q}_b\}$, where $U_t$ denotes the projection basis after $t$ mini-batch updates.

Because the ranking objective in Eq.~\eqref{eq:problem-obj} relies on discrete document orderings, we use a differentiable proxy that extends single-positive InfoNCE~\cite{oord2018cpc} to queries with multiple relevant passages. With projected scores $s_{U_t}$ from Eq.~\eqref{eq:scores} and temperature $\tau>0$, the per-query loss is given by
\begin{equation}
\ell(q;U_t) = -\log\frac{\sum_{p\in\mathcal{P}(q)}\exp\!\left(s_{U_t}(q,p)/\tau\right)}{\sum_{c\in\mathcal{C}(q)}\exp\!\left(s_{U_t}(q,c)/\tau\right)}.
\label{eq:infonce}
\end{equation}
The denominator normalizes scores over all candidates, while the numerator sums the unnormalized weights of the relevant passages. Their ratio gives the total softmax probability assigned to those passages, so minimizing the loss favors them over sampled negatives. During optimization, the encoder remains frozen and only $U_t$ is updated.

The mini-batch loss averages the per-query losses:
\begin{equation}
\mathcal{L}(U_t)=\frac{1}{|\mathcal{Q}_b|}\sum_{q\in\mathcal{Q}_b}\ell(q;U_t).
\label{eq:batch-loss}
\end{equation}
Given the Euclidean gradient $G_t=\nabla_{U_t}\mathcal{L}(U_t)$, the horizontal projection in Eq.~\eqref{eq:riemannian-grad} removes its component along the current subspace. GRADE then takes a descent step with learning rate $\eta>0$. The resulting iterate $Y_t$ is generally not column-orthonormal, so GRADE computes its thin QR factorization $Y_t=QR$, where $Q\in\mathbb{R}^{D\times k}$ has orthonormal columns and $R\in\mathbb{R}^{k\times k}$ is upper triangular. To fix the column signs, GRADE constructs a diagonal matrix $S$ with $S_{ii}=-1$ if $R_{ii}<0$ and $S_{ii}=+1$ otherwise. The full update is
\begin{equation}
\begin{aligned}
\Delta_t &= G_t-U_t(U_t^{\top}G_t), \\
Y_t &= U_t-\eta\Delta_t, \\
(Q,R) &= \operatorname{qr}(Y_t), \\
U_{t+1} &= QS.
\end{aligned}
\label{eq:grade-update}
\end{equation}
Multiplying $Q$ by $S$ changes only the column signs, leaving the columns orthonormal and their span unchanged.

The loss on sampled candidates drives basis updates, while DEV nDCG@10 determines which checkpoint to export. At the end of each epoch $e$ in the nonempty checkpoint set $\mathcal{E}\subseteq\{1,\ldots,T\}$, GRADE evaluates the current basis on the DEV split $\mathcal{D}_{\mathrm{dev}}$ and exports the highest-scoring one as $U^{\star}$.

\begin{algorithm}[t]
\caption{GRADE Offline Subspace Optimization}
\label{alg:training}
\small
\begin{algorithmic}[1]
\REQUIRE $X,\ \mathcal{Q},\ \{\mathcal{P}(q)\},\ \{\mathcal{H}(q)\},\ \mathcal{D}_{\mathrm{dev}}$; $k,n,\eta,\tau,T,\mathcal{E}$.
\ENSURE $U^{\star}\in\mathrm{St}(D,k)$.
\STATE $U_0\gets V_{:,1:k}$, $t\gets 0$
\FOR{$e=1,\ldots,T$}
  \STATE Sample $\mathcal{N}(q)$ and form $\mathcal{C}(q)$ for each $q\in\mathcal{Q}$
  \STATE Partition $\mathcal{Q}$ into mini-batches $\{\mathcal{Q}_b\}$
  \FOR{each $\mathcal{Q}_b$}
    \STATE Compute $\mathcal{L}(U_t)$ by Eq.~\eqref{eq:batch-loss}
    \STATE Update $U_{t+1}$ by Eq.~\eqref{eq:grade-update}; $t\gets t+1$
  \ENDFOR
  \IF{$e\in\mathcal{E}$}
    \STATE Update $U^{\star}$ by nDCG@10 on $\mathcal{D}_{\mathrm{dev}}$
  \ENDIF
\ENDFOR
\RETURN $U^{\star}$
\end{algorithmic}
\end{algorithm}

\subsection{Indexing, Online Serving, and Paradigm Comparison}
\label{sec:cost}

\begin{table}[t]
\caption{Storage and per-query cost across compression methods.}
\label{tab:paradigms}
\centering
\scriptsize
\setlength{\tabcolsep}{1.4pt}
\renewcommand{\arraystretch}{1.2}
\begin{tabular}{lccccc}
\hline
\rowcolor{tableheader} Method & Sup. & Compressor & Vectors & Query Work & $k$-ANN \\
\hline
Prefix & No & 0 & $4Nk$ & $O(Nk)$ & Yes \\
PCA / SpecTemp & No & $4Dk$ & $4Nk$ & $O(Dk{+}Nk)$ & Yes \\
Query-norm & No & 0 & $4ND$ & $O(D{+}ND)^*$ & No \\
\noalign{\vskip 1.5pt}\hline\noalign{\vskip 1.5pt}
Matryoshka-Adaptor & Yes & $4P_{\mathrm{M}}$ & $4Nk$ & $O(D^2{+}Nk)$ & Yes \\
Learning-to-Select & Yes & $4P_{\mathrm{L}}$ & $4ND$ & $O(D^2{+}ND)^*$ & No \\
\shortstack[l]{AdaWidth, w/ router} & Yes & $4(Dh{+}P_{\mathrm{R}})$ & $4Nh$ & $O(Dh{+}Nm){+}T_{\mathrm{route}}$\textsuperscript{\(\dagger\)} & No \\
\shortstack[l]{AdaWidth, w/o router} & Yes & $4Dk$ & $4Nk$ & $O(Dk{+}Nk)$ & Yes \\
\hline
\rowcolor{gsdhighlight} GRADE & Yes & $4Dk$ & $4Nk$ & $O(Dk{+}Nk)$ & Yes \\
\hline
\multicolumn{6}{l}{\parbox{0.97\columnwidth}{\vspace{2pt}\scriptsize Sup. denotes supervision. Compressor and Vectors give FP32 storage in bytes. $P_{\mathrm{M}}$, $P_{\mathrm{L}}$, and $P_{\mathrm{R}}$ count parameters for the Matryoshka-Adaptor residual MLP, Learning-to-Select mask predictor, and AdaWidth router. $k$-ANN denotes one shared physical $k$-dimensional ANN index. $^*$Masked-query dense scan. $^{\dagger}$Final width $m\in\{\ell,h\}$. $T_{\mathrm{route}}$ covers score statistics and routing.}}
\end{tabular}
\par
\end{table}

GRADE uses the learned basis $U^{\star}\in\mathrm{St}(D,k)$ to project all $N$ corpus vectors offline. The rows of $Z=XU^{\star}$ form a contiguous row-major \texttt{float32} array of $k$-dimensional vectors for building the vector index. The raw vector payload drops from $4ND$ to $4Nk$ bytes, and the shared basis adds $4Dk$ bytes independent of $N$. At serving time, GRADE projects only the incoming query as $z_q=(U^{\star})^{\top}q$ and scores the stored $k$-dimensional document vectors directly by inner product. For GRADE-cos, we normalize the projected documents offline and the projected query online, so the same inner product returns cosine similarity. 

Table~\ref{tab:paradigms} compares FP32 corpus-vector storage, compressor parameters, and per-query work for an exact scan of all $N$ documents. Prefix, PCA, Spectral Tempering, fixed-width AdaWidth, Matryoshka-Adaptor, and GRADE all apply a fixed map once at index build time, enabling a shared $k$-dimensional index and $4Nk$ bytes of corpus storage. Among these, the linear projections PCA, Spectral Tempering, fixed-width AdaWidth, and GRADE require $O(Dk+Nk)$ work per query when counted as dense inference matrices. 

In contrast, query-adaptive methods vary active coordinates across queries and cannot share a single $k$-dimensional index. Query-norm and Learning-to-Select~\cite{wu2026lts} select $k$ coordinates per query via masked scans, which still require storing full $D$-dimensional vectors. Routed AdaWidth projects the query to $h$ and scores all $N$ documents at an initial width $m_0=64$. Its router uses statistics of these initial scores to choose between a narrow width $\ell$ and a wider width $h$. For the selected width $m$, scoring reuses the initial dot products and squared norms and evaluates only the remaining $m-m_0$ coordinates. Consequently, total scoring takes $O(Nm)$ work, and corpus storage requires $4Nh$ bytes for the widest prefix.

\subsection{Dual-Regime Computation for Wide Subspaces}
\label{sec:complement}

Because $\mathrm{Gr}(k,D)$ is bijective to $\mathrm{Gr}(D{-}k,D)$ by orthogonal complementation, GRADE lowers training cost for $k > D/2$ by optimizing a smaller complement basis $B_t \in \mathrm{St}(D,m)$ of width $m = D{-}k$. Initializing $B_0$ with the trailing $m$ PCA eigenvectors spans the same top-$k$ subspace while bounding active width by $\min(k, D{-}k)$. Since $P_U = I_D - BB^{\top}$, GRADE obtains retained dot scores and squared norms by subtracting complement terms from ambient values as
\begin{equation}
\begin{aligned}
s_U^{\mathrm{dot}}(q,d) &= q^{\top}d - (B^{\top}q)^{\top}(B^{\top}d), \\
\|z_x\|_2^2 &= \max\!\left(\|x\|_2^2 - \|B^{\top}x\|_2^2,\, \varepsilon\right).
\end{aligned}
\label{eq:complement}
\end{equation}
The squared-norm floor $\varepsilon=10^{-12}$ guards against numerical cancellation.
GRADE-dot feeds $s_U^{\mathrm{dot}}(q,d)$ directly into Eq.~\eqref{eq:infonce}, whereas GRADE-cos combines both quantities in Eq.~\eqref{eq:scores} first. Running Algorithm~\ref{alg:training} on $B_t$ replaces $k$ with $m$, cutting projection cost linearly and QR retraction cost quadratically from $O(Dk^2)$ to $O(Dm^2)$. At validation checkpoints and completion, GRADE recovers $U_t$ from the trailing $k$ columns of the complete QR factorization of $B_t$ and exports the DEV-optimal $U^{\star}$.

\section{Experimental Setup}
\label{sec:setup}

In this section, we describe our frozen encoders, evaluation benchmarks, baseline methods, evaluation metrics, and implementation details.

\subsection{Encoders and Datasets} 
\label{sec:datasets}
\begin{table}[t]
\caption{Dataset statistics detailing the domain, corpus size, and query counts across the TRAIN, DEV, and TEST splits.}
\label{tab:datasets}
\centering
\scriptsize
\setlength{\tabcolsep}{3.4pt}
\renewcommand{\arraystretch}{1.15}
\begin{tabular}{llrrrr}
\hline
\rowcolor{tableheader} Dataset & Domain / Task & Corpus $N$ & TRAIN & DEV & TEST \\
\hline
SciFact~\cite{wadden2020scifact} & Scientific claims & 5,183 & 728 & 81 & 300 \\
NFCorpus~\cite{boteva2016nfcorpus} & Biomedical IR & 3,633 & 2,590 & 324 & 323 \\
ArguAna~\cite{wachsmuth2018arguana} & Argument retrieval & 8,674 & 840 & 281 & 281 \\
FiQA~\cite{maia2018fiqa} & Financial QA & 57,638 & 5,500 & 500 & 648 \\
Quora~\cite{thakur2021beir} & Duplicate questions & 522,931 & 6,000 & 2,000 & 2,000 \\
\noalign{\vskip 1.5pt}\hline\noalign{\vskip 1.5pt}
MS MARCO~\cite{bajaj2016msmarco} & Web passage ranking & 8,841,823 & 45,000 & 5,000 & 6,980 \\
SSPR~\cite{chen2023esspr} & Same-style products & 6,493,240 & 23,040 & 2,560 & 4,967 \\
T\textsuperscript{2}Ranking~\cite{xie2023t2ranking} & Chinese passages & 2,303,643 & 23,224 & 2,580 & 24,831 \\
\hline
\end{tabular}
\end{table}

We evaluate three frozen encoders that differ in architecture, pretraining supervision, and native dimensionality. \textbf{Qwen3-Embedding-0.6B}~\cite{zhang2025qwen3embedding}, hereafter Qwen3-0.6B, is an instruction-aware causal Transformer with unsupervised pretraining followed by supervised fine-tuning. It outputs 1024-dimensional $\ell_2$-normalized embeddings for dot-product scoring and prepends instructions only to queries. \textbf{BGE-large-en-v1.5}~\cite{xiao2024cpack}, hereafter BGE-large, is an English bidirectional encoder trained with supervised contrastive learning that produces 1024-dimensional $\ell_2$-normalized embeddings and supports optional query instructions. \textbf{Contriever}~\cite{izacard2021contriever} is a bidirectional encoder pretrained with unsupervised contrastive learning and mean pooling, producing 768-dimensional embeddings for inner-product scoring.

Table~\ref{tab:datasets} summarizes the five BEIR benchmarks~\cite{thakur2021beir} and three large-scale workloads, along with their corpus sizes and split counts. We evaluate all three encoders on SciFact, NFCorpus, ArguAna, FiQA, and Quora, and Qwen3-0.6B on MS MARCO, SSPR~\cite{chen2023esspr}, and T\textsuperscript{2}Ranking~\cite{xie2023t2ranking}. 
To construct the query splits, we retain the official BEIR splits for NFCorpus and FiQA, while repartitioning BEIR test queries roughly $6{:}2{:}2$ for ArguAna and Quora. For SciFact, MS MARCO, and T\textsuperscript{2}Ranking, we use the official development set as TEST and partition the training queries roughly $9{:}1$ into TRAIN and DEV, subsampling the training set without replacement for MS MARCO and T\textsuperscript{2}Ranking. For SSPR, we subsample distinct product IDs from official positive training pairs and split them $9{:}1$ into TRAIN and DEV, while TEST is evaluated over the shared catalog.

\subsection{Baselines}
\label{sec:baselines}
We benchmark GRADE against uncompressed \textbf{Full} retrieval, five training-free methods, and three supervised baselines, summarized in Section~\ref{sec:related} and Table~\ref{tab:paradigms}. \textbf{Prefix} and \textbf{PCA} use cosine similarity, whereas \textbf{Prefix-dot}, \textbf{Spectral Tempering}, and \textbf{Query-norm} use inner products.
For supervised baselines, \textbf{Matryoshka-Adaptor} scores the first $k$ adapted coordinates with cosine similarity. \textbf{Learning-to-Select} selects exactly $k$ coordinates per query, and \textbf{AdaWidth} keeps the first $k$ rotated coordinates with dynamic routing disabled.

\subsection{Evaluation Metrics}
\label{sec:metrics}

All evaluations rank the full corpus at cutoff $K=10$ without candidate prefiltering unless stated otherwise. We report query-averaged nDCG@10 for retrieval quality, with Avg in Table~\ref{tab:main64} denoting the equal-weight mean across the five BEIR datasets. Under the same encoder, dataset, and split, $\Delta\text{nDCG@10}$ is the compressed score minus Full's score. Under the same condition, nDCG@10 retention, denoted Ret.\ in Table~\ref{tab:msmarco-widths}, is the percentage ratio of compressed to Full nDCG@10. For system efficiency, we report throughput in queries per second (QPS) and peak resident memory in GiB (RSS) in Table~\ref{tab:system-tradeoff} and Section~\ref{sec:msmarco}. We also report batch P95 latency in ms in Section~\ref{sec:msmarco} and offline index build time in Fig.~\ref{fig:msmarco-build98}. Retention, QPS speedups, and peak RSS reductions all use Full on the same backend as the reference.

Training-free baselines are deterministic. Repeated evaluations span three seeds for supervised methods and three runs for system profiling. We report means and sample standard deviations for supervised retrieval metrics, QPS, batch P95 latency, and build time. Sample standard deviation is abbreviated as SD and denoted by $\pm$ or error bars. For the remaining metrics, we report TEST retention as the mean and peak RSS as the maximum snapshot.

\subsection{Implementation Details}
\label{sec:impl}

\emph{GRADE training and hyperparameter grid.} Each query keeps a top-1,000 offline hard-negative pool $\mathcal{H}(q)$ and samples $n=\min(64,|\mathcal{H}(q)|)$ negatives per epoch. Algorithm~\ref{alg:training} runs for $T=100$ epochs with batch size $|\mathcal{Q}_b|=32$ on the five BEIR datasets and 512 on MS MARCO, SSPR, and T\textsuperscript{2}Ranking. GRADE-dot and GRADE-cos independently select $\eta\in\{0.001, 0.003, 0.01, 0.03, 0.1, 0.3, 1.0\}$, $\tau\in\{0.01, 0.05, 0.1\}$, and $e\in\mathcal{E}=\{5, 10, 20, 40, 60, 80, 100\}$ by DEV nDCG@10.

\emph{Supervised baseline training.} Like GRADE, all supervised baselines select hyperparameters and checkpoints on the full frozen DEV split. In particular, we adopt the official implementation and configuration of \textbf{Learning-to-Select}~\cite{wu2026lts}. Besides, we train the \textbf{AdaWidth}~\cite{yang2026adawidth} Householder rotation and the \textbf{Matryoshka-Adaptor}~\cite{yoon-etal-2024-matryoshka} two-layer residual MLP jointly over widths $\{64,128,256,512,768\}$, omitting 768 for Contriever.
Matryoshka-Adaptor undergoes a two-stage training process. In the initial unsupervised stage, we train without relevance labels and select checkpoints using preservation loss on held-out corpus embeddings. For the subsequent supervised stage, as well as for AdaWidth, we select checkpoints by the equally weighted mean of full-corpus DEV nDCG@10 across the training widths. All other settings follow their original configurations.

\emph{Target-driven width selection.} For the retention-targeted benchmarks in Section~\ref{sec:msmarco}, each method selects the smallest tested width $k$ that meets the MS MARCO DEV retention target under exact search. We reuse that width on both ANN indexes. Width counts stored dimensions for most methods. Query-norm and Learning-to-Select instead select $k$ coordinates per query while storing the 1024-dimensional Full index.

\emph{FAISS indexing and profiling.} All FAISS benchmarks in Fig.~\ref{fig:rss_qps}, Table~\ref{tab:system-tradeoff}, and Section~\ref{sec:msmarco} index \texttt{float32} embeddings from Qwen3-0.6B. 
We configure IVFFlat with $\texttt{nlist}=4096$ and HNSW~\cite{malkov2020hnsw} with $M=16$ and $\texttt{efConstruction}=128$. To set the search parameter, we select the smallest value at which full-dimensional ANN search reaches at least $99\%$ of exact-search nDCG@10 on DEV. This selected parameter is then applied across all methods.
The resulting $(\texttt{nprobe}, \texttt{efSearch})$ pairs are (512,512) for MS MARCO, (32,128) for SSPR, and (256,512) for T\textsuperscript{2}Ranking. Online profiling runs queries in batches of 128 to time query transformation and top-10 search, and samples RSS every 100~ms in a fresh process. For Fig.~\ref{fig:msmarco-build98}, we measure offline index build time, which includes loading embeddings, applying the fitted transform where applicable, and constructing the index.

\emph{Hardware environment.} Offline subspace optimization and GPU retrieval ran on six 48\,GB NVIDIA L40 GPUs, dual Intel Xeon Gold 6530 CPUs with 64 physical cores, and 566\,GiB of RAM. CPU throughput and peak RSS measurements in Fig.~\ref{fig:rss_qps}, Table~\ref{tab:system-tradeoff}, and Section~\ref{sec:msmarco} were taken on a system with dual Intel Xeon E5-2650 v4 CPUs and 126\,GiB of RAM, with each run pinned to 12 physical cores and 12 threads on NUMA node~0.

\section{Results}
\label{sec:results}

This section evaluates GRADE across retrieval effectiveness, system efficiency, and optimization mechanics. Sections~\ref{sec:main} to~\ref{sec:width} cover $k=64$ ranking quality, width scaling to $k=768$, and MS MARCO efficiency, while Sections~\ref{sec:update-ablation} to~\ref{sec:sensitivity} examine manifold updates and hyperparameter sensitivity.

\subsection{Main Comparison at Low Width}
\label{sec:main}

\begin{table*}[t]
\caption{nDCG@10 on the test splits of five BEIR datasets across three encoders ($k=64$).}
\label{tab:main64}
\centering
\fontsize{9.5}{11}\selectfont
\renewcommand{\sd}[2]{#1{\fontsize{6}{7}\selectfont$\pm$#2}}
\renewcommand{\sdlt}[2]{#1{\fontsize{6}{7}\selectfont#2}}
\setlength{\tabcolsep}{6.9pt}
\renewcommand{\arraystretch}{1.08}
\begin{tabular}{llcccccc}
\toprule
\rowcolor{tableheader} Encoder & Method & SciFact & NFCorpus & ArguAna & FiQA & Quora & Avg \\
\midrule
\multirow{11}{*}{\begin{tabular}[c]{@{}l@{}}Qwen3-0.6B\\$D=1024$\end{tabular}}
 & Full & 0.7051 & \textbf{0.3741} & \textbf{0.6847} & \textbf{0.4635} & \textbf{0.8834} & \textbf{0.6222} \\
\cmidrule{2-8}
 & Prefix & 0.5443 & 0.2813 & 0.6021 & 0.3444 & 0.8397 & 0.5224 \\
 & Prefix-dot & 0.4192 & 0.2495 & 0.5056 & 0.2307 & 0.6886 & 0.4187 \\
 & PCA & 0.6306 & 0.3081 & 0.5966 & 0.3802 & 0.8223 & 0.5476 \\
 & Spectral Tempering & 0.6275 & 0.3256 & 0.5795 & 0.3741 & 0.8389 & 0.5491 \\
 & Query-norm & 0.6706 & 0.3404 & 0.6218 & \textbf{0.4288} & 0.8597 & 0.5843 \\
\noalign{\vskip 1.5pt}\cmidrule{2-8}\noalign{\vskip 1.5pt}
 & Matryoshka-Adaptor & \sd{0.6062}{0.003} & \sd{0.3080}{0.001} & \sd{0.5991}{0.006} & \sd{0.3644}{0.003} & \sd{0.8451}{0.002} & 0.5446 \\
 & Learning-to-Select & \sd{0.7821}{0.005} & \sd{0.3145}{0.004} & \sd{0.4022}{0.012} & \sd{0.2883}{0.002} & \sd{0.8122}{0.004} & 0.5199 \\
 & AdaWidth & \sd{0.7655}{0.002} & \sdlt{0.3632}{<0.001} & \sd{0.6223}{0.005} & \sd{0.3757}{0.006} & \sdlt{0.8620}{<0.001} & 0.5977 \\
\cmidrule{2-8}
\rowcolor{gsdhighlight} \cellcolor{white} & GRADE-dot & \textbf{\sd{0.8023}{0.005}} & \sd{0.3655}{0.003} & \sd{0.6418}{0.001} & \sd{0.3698}{0.002} & \sdlt{0.8137}{<0.001} & 0.5986 \\
\rowcolor{gsdhighlight} \cellcolor{white} & GRADE-cos & \sd{0.7911}{0.021} & \textbf{\sd{0.3728}{0.001}} & \textbf{\sd{0.6687}{0.006}} & \sdlt{0.4025}{<0.001} & \textbf{\sd{0.8624}{0.001}} & \textbf{0.6195} \\
\midrule
\multirow{11}{*}{\begin{tabular}[c]{@{}l@{}}BGE-large\\$D=1024$\end{tabular}}
 & Full & 0.7430 & \textbf{0.3805} & 0.6503 & \textbf{0.4502} & \textbf{0.8941} & \textbf{0.6236} \\
\cmidrule{2-8}
 & Prefix & 0.5556 & 0.2250 & 0.4349 & 0.2154 & 0.8649 & 0.4592 \\
 & Prefix-dot & 0.3133 & 0.1641 & 0.2615 & 0.0896 & 0.6641 & 0.2985 \\
 & PCA & 0.6161 & 0.2870 & 0.5567 & 0.2874 & 0.8411 & 0.5177 \\
 & Spectral Tempering & 0.6193 & 0.3130 & 0.5735 & 0.3098 & 0.8496 & 0.5330 \\
 & Query-norm & 0.6720 & 0.3270 & 0.5899 & 0.3569 & \textbf{0.8795} & 0.5650 \\
\noalign{\vskip 1.5pt}\cmidrule{2-8}\noalign{\vskip 1.5pt}
 & Matryoshka-Adaptor & \sd{0.5801}{0.005} & \sd{0.2339}{0.010} & \sd{0.4630}{0.004} & \sd{0.2341}{0.007} & \sdlt{0.8654}{<0.001} & 0.4753 \\
 & Learning-to-Select & \sd{0.7544}{0.010} & \sd{0.2783}{0.005} & \sd{0.2871}{0.014} & \sd{0.2328}{0.015} & \sd{0.8472}{0.002} & 0.4799 \\
 & AdaWidth & \sd{0.7637}{0.004} & \sd{0.3669}{0.003} & \sd{0.5359}{0.011} & \sd{0.3153}{0.003} & \sd{0.8731}{0.003} & 0.5710 \\
\cmidrule{2-8}
\rowcolor{gsdhighlight} \cellcolor{white} & GRADE-dot & \sd{0.8143}{0.004} & \sd{0.3508}{0.002} & \sdlt{0.6473}{<0.001} & \sdlt{0.3293}{<0.001} & \sdlt{0.8237}{<0.001} & 0.5931 \\
\rowcolor{gsdhighlight} \cellcolor{white} & GRADE-cos & \textbf{\sd{0.8225}{0.010}} & \textbf{\sdlt{0.3675}{<0.001}} & \textbf{\sd{0.6510}{0.006}} & \textbf{\sd{0.3578}{0.004}} & \sd{0.8679}{0.003} & \textbf{0.6133} \\
\midrule
\multirow{11}{*}{\begin{tabular}[c]{@{}l@{}}Contriever\\$D=768$\end{tabular}}
 & Full & 0.5710 & 0.2707 & \textbf{0.5043} & 0.1241 & 0.8316 & 0.4603 \\
\cmidrule{2-8}
 & Prefix & 0.2829 & 0.0931 & 0.2384 & 0.0382 & 0.7852 & 0.2876 \\
 & Prefix-dot & 0.2182 & 0.0802 & 0.1930 & 0.0241 & 0.6030 & 0.2237 \\
 & PCA & 0.2326 & 0.1030 & 0.3553 & 0.0439 & 0.6671 & 0.2804 \\
 & Spectral Tempering & 0.3183 & 0.1432 & 0.4003 & 0.0580 & 0.7037 & 0.3247 \\
 & Query-norm & 0.4250 & 0.1690 & 0.4365 & 0.0718 & 0.7946 & 0.3794 \\
\noalign{\vskip 1.5pt}\cmidrule{2-8}\noalign{\vskip 1.5pt}
 & Matryoshka-Adaptor & \sd{0.2512}{0.012} & \sd{0.1015}{0.002} & \sd{0.2782}{0.012} & \sd{0.0474}{0.001} & \sd{0.7836}{0.001} & 0.2924 \\
 & Learning-to-Select & \sd{0.6708}{0.014} & \sd{0.1980}{0.006} & \sd{0.2069}{0.004} & \sd{0.0759}{0.002} & \sd{0.7324}{0.001} & 0.3768 \\
 & AdaWidth & \sd{0.5534}{0.006} & \sd{0.2439}{0.004} & \sd{0.3284}{0.004} & \sd{0.1040}{0.007} & \sd{0.8252}{0.004} & 0.4109 \\
\cmidrule{2-8}
\rowcolor{gsdhighlight} \cellcolor{white} & GRADE-dot & \sd{0.7312}{0.006} & \sd{0.2429}{0.004} & \sd{0.4839}{0.002} & \sd{0.0769}{0.007} & \sdlt{0.7151}{<0.001} & 0.4500 \\
\rowcolor{gsdhighlight} \cellcolor{white} & GRADE-cos & \textbf{\sd{0.7625}{0.008}} & \textbf{\sd{0.2745}{0.002}} & \textbf{\sd{0.4964}{0.007}} & \textbf{\sd{0.1310}{0.003}} & \textbf{\sd{0.8316}{0.003}} & \textbf{0.4992} \\
\bottomrule
\end{tabular}
\end{table*}

We benchmark all methods at $k=64$ across five BEIR datasets and three frozen encoders, which yields $16\times$ compression for Qwen3-0.6B and BGE-large and $12\times$ compression for Contriever. Table~\ref{tab:main64} reports test nDCG@10 across all settings, with boldface marking the highest compressed score in each column of each encoder block. 
Overall, GRADE-cos achieves the highest macro-average nDCG@10 on all three backbones, leads all compressed baselines in 12 of the 15 cells, and matches or exceeds Full in 7 cells.

\emph{Overcoming the memory-quality trade-off against training-free reductions.} GRADE-cos beats static projections, namely Prefix, PCA, and Spectral Tempering, by 0.0704 to 0.2188 in mean nDCG@10, and exceeds Prefix-dot by up to 0.3148. Static projections underperform because unsupervised criteria preserve variance directions that hurt retrieval relevance. Query-norm is the strongest training-free baseline and beats GRADE-cos on two evaluation cells. Across the three encoders, GRADE-cos surpasses Query-norm by +0.0352 to +0.1198 in mean nDCG@10 while reducing the raw FP32 document-vector payload from $4ND$ to $4Nk$ bytes, as shown in Table~\ref{tab:paradigms}. Recombining coordinates on $\mathrm{Gr}(k,D)$ captures cross-axis semantic interactions within a single offline-compressed index. Offline subspace projection avoids the per-query coordinate gathering that keeps Query-norm tied to a $4ND$-byte corpus.

\emph{Comparison with supervised baselines at $k=64$.} GRADE-cos outperforms all supervised post-hoc baselines in mean nDCG@10. Across the three encoders, it leads Learning-to-Select by 0.0996 to 0.1334, Matryoshka-Adaptor by 0.0749 to 0.2068, and AdaWidth without routing by 0.0217 to 0.0882. These gains stem from two structural advantages. Unlike Learning-to-Select, which restricts selection to axis-aligned masks, GRADE combines coordinates linearly. Unlike Matryoshka-Adaptor and AdaWidth, which share representations across widths, GRADE optimizes a specific subspace for each target width. Beyond external baselines, GRADE-cos also exceeds GRADE-dot by 0.0202 to 0.0492 in mean nDCG@10. This improvement arises because cosine scoring ranks documents by angular alignment in the learned subspace, preventing variations in projected document norm from distorting similarity rankings.

\emph{Surpassing full-dimensional retrieval via task-specific denoising.} Gains over full-dimensional retrieval depend on backbone pretraining alignment. For the unsupervised encoder Contriever, GRADE-cos improves mean nDCG@10 by +0.0388 over the Full baseline. This gain arises because projecting onto a 64-dimensional subspace removes noise scattered across unsupervised coordinates. For supervised encoders such as Qwen3-0.6B and BGE-large, GRADE-cos retains $99.6\%$ and $98.3\%$ of Full mean nDCG@10. At the same time, it lifts SciFact test nDCG@10 by +0.0860 and +0.0796. As a result, even with supervised alignment, full-dimensional spaces still carry task and domain interference on specialized fact-verification queries. Target-width optimization effectively suppresses this interference.

\subsection{Effect of Subspace Width}
\label{sec:width}
\begin{figure*}[t]
\centering
\includegraphics[page=1,width=0.95\textwidth]{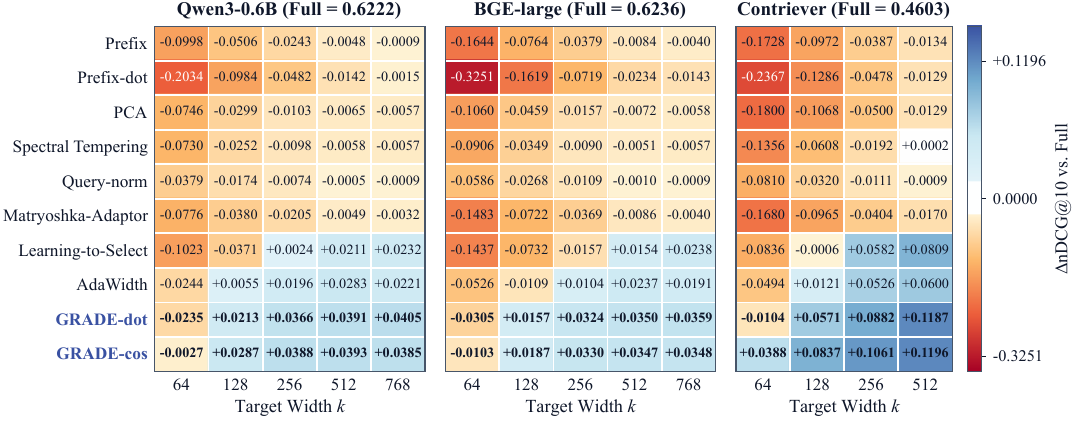}
\caption{Mean test nDCG@10 difference relative to the Full baseline across five BEIR datasets by encoder and embedding width.}
\label{fig:delta}
\end{figure*}

We evaluate all compressed methods across target widths $k\in\{64, 128, 256, 512, 768\}$, capping Contriever at $k=512$ due to its native dimension $D=768$. Fig.~\ref{fig:delta} reports the five-dataset macro-averaged test $\Delta\text{nDCG@10}$ relative to the uncompressed Full baseline for all three encoders. Across every backbone and width, both GRADE variants outperform all eight compressed baselines. At $k=128$, GRADE-cos even surpasses Full on every encoder.

\emph{Scaling regimes across method families.} Both GRADE variants retain their advantage over the compression baselines beyond $k=64$. Across the 11 encoder--width combinations with $k>64$, GRADE-cos leads the strongest baseline at the same width by 0.0110 to 0.0716 in mean TEST nDCG@10. Training-free baselines generally approach Full as width increases, whereas both GRADE variants exceed Full by 0.0347 to 0.1196 at the tested widths of $k\ge512$. Among supervised baselines, AdaWidth and Learning-to-Select exceed Full at some wider settings, while Matryoshka-Adaptor remains below Full throughout. The advantage over the compressed baselines discussed in Section~\ref{sec:main} persists at every wider setting tested.

\emph{Retrieval quality and normalization across widths.} The gap in mean TEST nDCG@10 between GRADE-cos and GRADE-dot generally narrows as target width increases. At $k=64$, GRADE-cos leads by 0.0202 to 0.0492 across the three encoders; at $k=512$, the absolute difference drops below 0.001 on every encoder. This pattern guides scoring rule selection under a given width budget. For tight budgets such as $k=64$, cosine scoring delivers a substantial quality gain while requiring $\ell_2$ normalization of projected documents before indexing and projected queries at serving time. At $k=512$, dot-product scoring matches cosine retrieval quality while avoiding both normalization steps.

\subsection{Large-Scale Evaluation on MS MARCO}
\label{sec:msmarco}

\begin{figure}[t]
\centering
\includegraphics[width=\columnwidth,trim=5bp 0.75bp 10bp 7.5bp,clip]{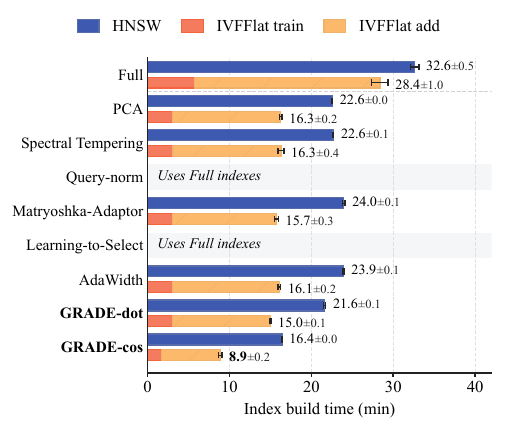}\par
\setlength{\abovecaptionskip}{4pt}
\nointerlineskip
\caption{Offline FAISS index build time on MS MARCO at the 98\% DEV retention target for Qwen3-0.6B.}
\label{fig:msmarco-build98}
\end{figure}

To assess system efficiency, we benchmark retrieval on MS MARCO at three nDCG@10 retention targets relative to Full: 90\%, 95\%, and 98\%. Table~\ref{tab:msmarco-widths} summarizes the selected width $k$, throughput, batch P95 latency, peak RSS, and ANN TEST retention. Fig.~\ref{fig:msmarco-build98} further shows offline index build times at the widths chosen for the 98\% DEV target.

\begin{table*}[t]
\centering
\begin{threeparttable}
\caption{Test retention and CPU retrieval efficiency of Qwen3-0.6B on MS MARCO using HNSW and IVFFlat at 90\%, 95\%, and 98\% DEV targets.}
\label{tab:msmarco-widths}
\fontsize{9}{11}\selectfont
\setlength{\tabcolsep}{1.2pt}
\renewcommand{\arraystretch}{1.1}
\colorlet{msmarcoGain}{teal!68!black}
\colorlet{msmarcoLoss}{red!57!black}
\newcommand{\msmarcorowgap}{0.7pt}
\newcommand{\msmarcospeed}[4]{\makebox[\msmarcomeanwidth][r]{#1}\makebox[\dimexpr\msmarcosdwidth+11pt\relax][l]{{\fontsize{7pt}{9pt}\selectfont#2}\hspace{3pt}{\fontsize{6.2pt}{7pt}\selectfont\color{#4}#3}}}
\newcommand{\msmarcorss}[3]{\if\relax\detokenize{#2}\relax
    \makebox[41pt][c]{#1}\else
    \makebox[18pt][r]{#1}\makebox[23pt][c]{\fontsize{6.2pt}{7pt}\selectfont\color{#3}#2}\fi}
\newcommand{\msmarcotarget}[1]{\rowcolor{black!7}\multicolumn{10}{l}{\hspace{3pt}\strut\textbf{Target: #1\% DEV nDCG@10 retention}}\\\specialrule{0.35pt}{0pt}{0.6pt}}
\def\msmarcomeanwidth{30pt}
\def\msmarcosdwidth{22pt}
\begin{tabular}{l c >{\hspace{3pt}\def\msmarcomeanwidth{30pt}\def\msmarcosdwidth{26pt}}c >{\def\msmarcomeanwidth{23pt}}c c c >{\def\msmarcomeanwidth{23pt}}c >{\def\msmarcomeanwidth{30pt}}c c c}
\toprule
& & \multicolumn{4}{c}{\textbf{HNSW}} & \multicolumn{4}{c}{\textbf{IVFFlat}} \\
\cmidrule(lr{2pt}){3-6}\cmidrule(l{2pt}r){7-10}
\rowcolor{tableheader}
Method & \makebox[20pt]{$k\,\downarrow$} &
\makebox[67pt]{QPS $\uparrow$} & \makebox[56pt]{P95 latency $\downarrow$} &
\makebox[41pt]{RSS $\downarrow$} & \makebox[30pt]{Ret. $\uparrow$} &
\makebox[56pt]{QPS $\uparrow$} & \makebox[63pt]{P95 latency $\downarrow$} &
\makebox[41pt]{RSS $\downarrow$} & \makebox[34pt]{Ret. $\uparrow$} \\
\midrule
Full & 1024 & \msmarcospeed{1,209.9}{$\pm$59.3}{}{black} & \msmarcospeed{118.8}{$\pm$8.1}{}{black} & \msmarcorss{35.1}{}{black!65} & 100.00 & \msmarcospeed{15.2}{\textpm\textless{}0.1}{}{black} & \msmarcospeed{8,692.5}{$\pm$19.7}{}{black} & \msmarcorss{33.9}{}{black!65} & 100.00 \\
\midrule
\msmarcotarget{90}
PCA & 128 & \msmarcospeed{2,420.8}{$\pm$7.6}{2.0\texttimes}{msmarcoGain} & \msmarcospeed{61.3}{$\pm$0.7}{1.9\texttimes}{msmarcoGain} & \msmarcorss{5.6}{84.1\%}{msmarcoGain} & 91.02 & \msmarcospeed{107.3}{$\pm$0.2}{7.0\texttimes}{msmarcoGain} & \msmarcospeed{1,235.2}{$\pm$0.5}{7.0\texttimes}{msmarcoGain} & \msmarcorss{4.4}{87.1\%}{msmarcoGain} & 91.19 \\
\addlinespace[\msmarcorowgap]
Spectral Tempering & 128 & \msmarcospeed{2,363.8}{$\pm$30.3}{2.0\texttimes}{msmarcoGain} & \msmarcospeed{65.8}{$\pm$4.7}{1.8\texttimes}{msmarcoGain} & \msmarcorss{5.6}{84.1\%}{msmarcoGain} & 91.90 & \msmarcospeed{109.5}{$\pm$0.3}{7.2\texttimes}{msmarcoGain} & \msmarcospeed{1,207.5}{$\pm$6.2}{7.2\texttimes}{msmarcoGain} & \msmarcorss{4.4}{87.1\%}{msmarcoGain} & 91.68 \\
\addlinespace[\msmarcorowgap]
Query-norm & 64 & \msmarcospeed{1,162.6}{$\pm$64.6}{1.0\texttimes}{black!65} & \msmarcospeed{129.6}{$\pm$15.7}{0.9\texttimes}{msmarcoLoss} & \msmarcorss{35.2}{-0.4\%}{msmarcoLoss} & 92.25 & \msmarcospeed{14.2}{\textpm\textless{}0.1}{0.9\texttimes}{msmarcoLoss} & \msmarcospeed{9,306.1}{$\pm$13.9}{0.9\texttimes}{msmarcoLoss} & \msmarcorss{34.0}{-0.4\%}{msmarcoLoss} & 92.15 \\
\addlinespace[3pt]
Matryoshka-Adaptor & 128 & \msmarcospeed{3,761.1}{$\pm$221.0}{3.1\texttimes}{msmarcoGain} & \msmarcospeed{48.3}{$\pm$7.1}{2.5\texttimes}{msmarcoGain} & \msmarcorss{5.7}{83.7\%}{msmarcoGain} & 92.06 & \msmarcospeed{114.1}{$\pm$0.3}{7.5\texttimes}{msmarcoGain} & \msmarcospeed{1,163.1}{$\pm$8.3}{7.5\texttimes}{msmarcoGain} & \msmarcorss{4.5}{86.7\%}{msmarcoGain} & 91.87 \\
\addlinespace[\msmarcorowgap]
Learning-to-Select & 256 & \msmarcospeed{1,107.5}{$\pm$100.5}{0.9\texttimes}{msmarcoLoss} & \msmarcospeed{142.9}{$\pm$23.6}{0.8\texttimes}{msmarcoLoss} & \msmarcorss{35.2}{-0.4\%}{msmarcoLoss} & 93.62 & \msmarcospeed{14.5}{\textpm\textless{}0.1}{1.0\texttimes}{black!65} & \msmarcospeed{9,134.4}{$\pm$2.2}{1.0\texttimes}{black!65} & \msmarcorss{34.0}{-0.4\%}{msmarcoLoss} & 93.41 \\
\addlinespace[\msmarcorowgap]
AdaWidth & 128 & \msmarcospeed{2,134.3}{$\pm$18.3}{1.8\texttimes}{msmarcoGain} & \msmarcospeed{68.9}{$\pm$1.5}{1.7\texttimes}{msmarcoGain} & \msmarcorss{5.6}{84.1\%}{msmarcoGain} & 91.77 & \msmarcospeed{111.8}{$\pm$0.3}{7.3\texttimes}{msmarcoGain} & \msmarcospeed{1,192.0}{$\pm$5.2}{7.3\texttimes}{msmarcoGain} & \msmarcorss{4.4}{87.1\%}{msmarcoGain} & 91.44 \\
\specialrule{0.4pt}{0.6pt}{0.6pt}
\rowcolor{gsdhighlight}GRADE-dot & 128 & \msmarcospeed{2,322.1}{$\pm$32.1}{1.9\texttimes}{msmarcoGain} & \msmarcospeed{62.0}{$\pm$0.8}{1.9\texttimes}{msmarcoGain} & \msmarcorss{5.6}{84.1\%}{msmarcoGain} & 89.08 & \msmarcospeed{109.8}{$\pm$0.3}{7.2\texttimes}{msmarcoGain} & \msmarcospeed{1,205.4}{$\pm$10.9}{7.2\texttimes}{msmarcoGain} & \msmarcorss{4.4}{87.1\%}{msmarcoGain} & 89.54 \\
\rowcolor{gsdhighlight}GRADE-cos & 128 & \msmarcospeed{2,248.3}{$\pm$60.3}{1.9\texttimes}{msmarcoGain} & \msmarcospeed{66.0}{$\pm$1.5}{1.8\texttimes}{msmarcoGain} & \msmarcorss{5.6}{84.1\%}{msmarcoGain} & 95.79 & \msmarcospeed{94.0}{$\pm$0.7}{6.2\texttimes}{msmarcoGain} & \msmarcospeed{1,464.5}{$\pm$18.1}{5.9\texttimes}{msmarcoGain} & \msmarcorss{4.4}{87.1\%}{msmarcoGain} & 95.32 \\
\midrule
\msmarcotarget{95}
PCA & 256 & \msmarcospeed{1,579.3}{$\pm$8.6}{1.3\texttimes}{msmarcoGain} & \msmarcospeed{91.6}{$\pm$0.7}{1.3\texttimes}{msmarcoGain} & \msmarcorss{9.8}{72.1\%}{msmarcoGain} & 96.98 & \msmarcospeed{55.3}{$\pm$0.1}{3.6\texttimes}{msmarcoGain} & \msmarcospeed{2,413.3}{$\pm$9.4}{3.6\texttimes}{msmarcoGain} & \msmarcorss{8.6}{74.7\%}{msmarcoGain} & 97.00 \\
\addlinespace[\msmarcorowgap]
Spectral Tempering & 256 & \msmarcospeed{1,561.7}{$\pm$21.7}{1.3\texttimes}{msmarcoGain} & \msmarcospeed{94.0}{$\pm$3.6}{1.3\texttimes}{msmarcoGain} & \msmarcorss{9.8}{72.1\%}{msmarcoGain} & 97.17 & \msmarcospeed{55.6}{$\pm$0.3}{3.6\texttimes}{msmarcoGain} & \msmarcospeed{2,401.0}{$\pm$33.8}{3.6\texttimes}{msmarcoGain} & \msmarcorss{8.6}{74.7\%}{msmarcoGain} & 96.89 \\
\addlinespace[\msmarcorowgap]
Query-norm & 128 & \msmarcospeed{1,146.8}{$\pm$58.7}{0.9\texttimes}{msmarcoLoss} & \msmarcospeed{133.4}{$\pm$15.7}{0.9\texttimes}{msmarcoLoss} & \msmarcorss{35.2}{-0.4\%}{msmarcoLoss} & 96.75 & \msmarcospeed{14.2}{\textpm\textless{}0.1}{0.9\texttimes}{msmarcoLoss} & \msmarcospeed{9,318.6}{$\pm$3.5}{0.9\texttimes}{msmarcoLoss} & \msmarcorss{34.0}{-0.4\%}{msmarcoLoss} & 96.61 \\
\addlinespace[3pt]
Matryoshka-Adaptor & 512 & \msmarcospeed{2,071.4}{$\pm$154.3}{1.7\texttimes}{msmarcoGain} & \msmarcospeed{81.7}{$\pm$16.3}{1.5\texttimes}{msmarcoGain} & \msmarcorss{18.4}{47.6\%}{msmarcoGain} & 98.87 & \msmarcospeed{28.6}{$\pm$0.2}{1.9\texttimes}{msmarcoGain} & \msmarcospeed{4,614.8}{$\pm$51.0}{1.9\texttimes}{msmarcoGain} & \msmarcorss{17.2}{49.3\%}{msmarcoGain} & 98.72 \\
\addlinespace[\msmarcorowgap]
Learning-to-Select & 512 & \msmarcospeed{1,169.5}{$\pm$38.3}{1.0\texttimes}{black!65} & \msmarcospeed{134.4}{$\pm$17.7}{0.9\texttimes}{msmarcoLoss} & \msmarcorss{35.2}{-0.4\%}{msmarcoLoss} & 98.60 & \msmarcospeed{14.4}{\textpm\textless{}0.1}{0.9\texttimes}{msmarcoLoss} & \msmarcospeed{9,191.1}{$\pm$8.6}{0.9\texttimes}{msmarcoLoss} & \msmarcorss{34.0}{-0.4\%}{msmarcoLoss} & 98.48 \\
\addlinespace[\msmarcorowgap]
AdaWidth & 256 & \msmarcospeed{1,500.4}{$\pm$14.6}{1.2\texttimes}{msmarcoGain} & \msmarcospeed{98.2}{$\pm$2.7}{1.2\texttimes}{msmarcoGain} & \msmarcorss{9.8}{72.1\%}{msmarcoGain} & 96.31 & \msmarcospeed{56.8}{$\pm$0.2}{3.7\texttimes}{msmarcoGain} & \msmarcospeed{2,359.0}{$\pm$10.8}{3.7\texttimes}{msmarcoGain} & \msmarcorss{8.6}{74.7\%}{msmarcoGain} & 95.97 \\
\specialrule{0.4pt}{0.6pt}{0.6pt}
\rowcolor{gsdhighlight}GRADE-dot & 256 & \msmarcospeed{1,580.5}{$\pm$14.6}{1.3\texttimes}{msmarcoGain} & \msmarcospeed{93.7}{$\pm$2.8}{1.3\texttimes}{msmarcoGain} & \msmarcorss{9.8}{72.1\%}{msmarcoGain} & 96.53 & \msmarcospeed{55.8}{$\pm$0.1}{3.7\texttimes}{msmarcoGain} & \msmarcospeed{2,366.1}{$\pm$15.7}{3.7\texttimes}{msmarcoGain} & \msmarcorss{8.6}{74.7\%}{msmarcoGain} & 96.59 \\
\rowcolor{gsdhighlight}GRADE-cos & 128 & \msmarcospeed{2,248.3}{$\pm$60.3}{1.9\texttimes}{msmarcoGain} & \msmarcospeed{66.0}{$\pm$1.5}{1.8\texttimes}{msmarcoGain} & \msmarcorss{5.6}{84.1\%}{msmarcoGain} & 95.79 & \msmarcospeed{94.0}{$\pm$0.7}{6.2\texttimes}{msmarcoGain} & \msmarcospeed{1,464.5}{$\pm$18.1}{5.9\texttimes}{msmarcoGain} & \msmarcorss{4.4}{87.1\%}{msmarcoGain} & 95.32 \\
\midrule
\msmarcotarget{98}
PCA & 512 & \msmarcospeed{1,097.4}{$\pm$15.1}{0.9\texttimes}{msmarcoLoss} & \msmarcospeed{127.0}{$\pm$1.5}{0.9\texttimes}{msmarcoLoss} & \msmarcorss{18.2}{48.1\%}{msmarcoGain} & 99.35 & \msmarcospeed{27.9}{$\pm$0.1}{1.8\texttimes}{msmarcoGain} & \msmarcospeed{4,777.9}{$\pm$21.8}{1.8\texttimes}{msmarcoGain} & \msmarcorss{17.0}{49.8\%}{msmarcoGain} & 99.02 \\
\addlinespace[\msmarcorowgap]
Spectral Tempering & 512 & \msmarcospeed{1,132.9}{$\pm$25.5}{0.9\texttimes}{msmarcoLoss} & \msmarcospeed{125.7}{$\pm$0.9}{0.9\texttimes}{msmarcoLoss} & \msmarcorss{18.2}{48.1\%}{msmarcoGain} & 99.22 & \msmarcospeed{29.9}{\textpm\textless{}0.1}{2.0\texttimes}{msmarcoGain} & \msmarcospeed{4,464.8}{$\pm$28.1}{1.9\texttimes}{msmarcoGain} & \msmarcorss{17.0}{49.8\%}{msmarcoGain} & 98.95 \\
\addlinespace[\msmarcorowgap]
Query-norm & 256 & \msmarcospeed{1,179.5}{$\pm$62.6}{1.0\texttimes}{black!65} & \msmarcospeed{130.6}{$\pm$16.8}{0.9\texttimes}{msmarcoLoss} & \msmarcorss{35.2}{-0.4\%}{msmarcoLoss} & 98.84 & \msmarcospeed{15.3}{\textpm\textless{}0.1}{1.0\texttimes}{black!65} & \msmarcospeed{8,636.2}{$\pm$12.3}{1.0\texttimes}{black!65} & \msmarcorss{34.0}{-0.4\%}{msmarcoLoss} & 98.64 \\
\addlinespace[3pt]
Matryoshka-Adaptor & 512 & \msmarcospeed{2,071.4}{$\pm$154.3}{1.7\texttimes}{msmarcoGain} & \msmarcospeed{81.7}{$\pm$16.3}{1.5\texttimes}{msmarcoGain} & \msmarcorss{18.4}{47.6\%}{msmarcoGain} & 98.87 & \msmarcospeed{28.6}{$\pm$0.2}{1.9\texttimes}{msmarcoGain} & \msmarcospeed{4,614.8}{$\pm$51.0}{1.9\texttimes}{msmarcoGain} & \msmarcorss{17.2}{49.3\%}{msmarcoGain} & 98.72 \\
\addlinespace[\msmarcorowgap]
Learning-to-Select & 768 & \msmarcospeed{1,063.4}{$\pm$31.7}{0.9\texttimes}{msmarcoLoss} & \msmarcospeed{157.7}{$\pm$8.5}{0.8\texttimes}{msmarcoLoss} & \msmarcorss{35.2}{-0.4\%}{msmarcoLoss} & 99.82 & \msmarcospeed{14.3}{\textpm\textless{}0.1}{0.9\texttimes}{msmarcoLoss} & \msmarcospeed{9,266.5}{$\pm$25.2}{0.9\texttimes}{msmarcoLoss} & \msmarcorss{34.0}{-0.4\%}{msmarcoLoss} & 99.49 \\
\addlinespace[\msmarcorowgap]
AdaWidth & 512 & \msmarcospeed{1,110.4}{$\pm$8.3}{0.9\texttimes}{msmarcoLoss} & \msmarcospeed{126.9}{$\pm$1.1}{0.9\texttimes}{msmarcoLoss} & \msmarcorss{18.2}{48.1\%}{msmarcoGain} & 99.39 & \msmarcospeed{28.7}{\textpm\textless{}0.1}{1.9\texttimes}{msmarcoGain} & \msmarcospeed{4,633.6}{$\pm$12.3}{1.9\texttimes}{msmarcoGain} & \msmarcorss{17.0}{49.8\%}{msmarcoGain} & 99.32 \\
\specialrule{0.4pt}{0.6pt}{0.6pt}
\rowcolor{gsdhighlight}GRADE-dot & 512 & \msmarcospeed{1,108.8}{$\pm$10.4}{0.9\texttimes}{msmarcoLoss} & \msmarcospeed{127.1}{$\pm$1.6}{0.9\texttimes}{msmarcoLoss} & \msmarcorss{18.2}{48.1\%}{msmarcoGain} & 101.33 & \msmarcospeed{28.5}{\textpm\textless{}0.1}{1.9\texttimes}{msmarcoGain} & \msmarcospeed{4,624.0}{$\pm$15.4}{1.9\texttimes}{msmarcoGain} & \msmarcorss{17.0}{49.8\%}{msmarcoGain} & 100.86 \\
\rowcolor{gsdhighlight}GRADE-cos & 256 & \msmarcospeed{1,489.5}{$\pm$46.4}{1.2\texttimes}{msmarcoGain} & \msmarcospeed{99.0}{$\pm$3.4}{1.2\texttimes}{msmarcoGain} & \msmarcorss{9.8}{72.1\%}{msmarcoGain} & 99.21 & \msmarcospeed{58.2}{$\pm$0.1}{3.8\texttimes}{msmarcoGain} & \msmarcospeed{2,304.2}{$\pm$6.2}{3.8\texttimes}{msmarcoGain} & \msmarcorss{8.6}{74.7\%}{msmarcoGain} & 98.52 \\
\bottomrule

\end{tabular}
\vspace{-8pt}
\begin{tablenotes}[flushleft]
\footnotesize
\item[] Units: dimensions for $k$, queries/s for QPS, ms for P95 latency, and GiB for RSS. Relative to Full on the same index backend, reported metrics cover RSS changes, Ret. as test nDCG@10 retention in \%, and speedups as method/Full QPS and Full/method batch P95 latency ratios.
\end{tablenotes}
\end{threeparttable}
\end{table*}

\emph{Dimensionality and memory at tight retention targets.} Under a relaxed 90\% nDCG@10 retention target, most compressed baselines suffice at $k=128$. As the retention target tightens to 95\% and 98\%, preserving finer ranking fidelity requires higher capacity from existing methods. Static and adaptive baselines must expand to $k=256$ at 95\% retention and to $k=512$ at 98\% retention, while Matryoshka-Adaptor already requires $k=512$ at 95\%. Meanwhile, Query-norm and Learning-to-Select select dimensions dynamically per query and still rely on the full 1024-dimensional index, saving zero memory and adding a 0.4\% RSS overhead. By contrast, GRADE-cos meets the 95\% target at $k=128$ and the 98\% target at $k=256$, cutting the required dimensionality in half. Across all methods, RSS memory scales closely with stored vector dimensionality. At 98\% retention, GRADE-cos reduces RSS memory by over 72\% relative to the Full index, bringing HNSW down to 9.8 GiB and IVFFlat down to 8.6 GiB. This footprint is nearly half that of 512-dimensional competitors, allowing high-retention indexes to fit onto much smaller memory instances.

\emph{Online throughput and latency across index backends.} At the widths selected for the 98\% DEV retention target, Query-norm and Learning-to-Select achieve throughput close to or below that of Full. Learning-to-Select raises HNSW batch P95 latency to 157.7 ms, corresponding to a latency speedup of $0.8\times$ relative to Full. PCA, Spectral Tempering, AdaWidth, and GRADE-dot at $k=512$ reach $1.8\times$ to $2.0\times$ the throughput of Full on IVFFlat but only about $0.9\times$ on HNSW. Shorter vectors reduce the work per distance computation, but the throughput gains observed on IVFFlat do not carry over to HNSW for these methods. By contrast, GRADE-cos at $k=256$ reaches $1.2\times$ the throughput of Full on HNSW and $3.8\times$ on IVFFlat. It lowers HNSW batch P95 latency from 118.8 to 99.0 ms. In ANN search on TEST, GRADE-cos retains 99.21\% of Full nDCG@10 on HNSW and 98.52\% on IVFFlat.

\emph{Offline index construction cost.} At the 98\% DEV target, Query-norm and Learning-to-Select reuse the Full indexes, which take an average of 32.6 min to build for HNSW and 28.4 min for IVFFlat. The 512-dimensional indexes take 21.6 to 24.0 min on HNSW and 15.0 to 16.3 min on IVFFlat. GRADE-cos meets the same DEV target at half their stored width, so each distance computation processes fewer coordinates during HNSW graph construction and IVFFlat training and insertion. GRADE-cos has the shortest mean build time on both backends, at 16.4 min on HNSW and 8.9 min on IVFFlat. These times correspond to speedups of $2.0\times$ and $3.2\times$ over Full, respectively.

\emph{Indexing and search trade-offs.} At the same 98\% DEV retention target, Matryoshka-Adaptor achieves $1.4\times$ the HNSW throughput of GRADE-cos and has lower batch P95 latency than GRADE-cos, yet GRADE-cos excels across other metrics. Across three HNSW runs, Matryoshka-Adaptor exhibits $4.8\times$ the SD of batch P95 latency, at 16.3 ms versus 3.4 ms for GRADE-cos. On both backends, GRADE-cos uses half the stored width and about half the peak RSS, while cutting build time by 31.5\% on HNSW and 43.5\% on IVFFlat. Moreover, it doubles throughput and halves batch P95 latency on IVFFlat, making it ideal for tight memory budgets or frequent rebuilds reusing fitted transforms.

\subsection{Effect of Orthogonality and Grassmann Updates}
\label{sec:update-ablation}
To separate the effects of orthogonality constraints and Grassmann updates, we compare three update rules on SciFact at $k=64$ across all three encoders. 
LinearSGD applies unconstrained Euclidean updates. Euclidean+QR enforces orthogonality by applying Euclidean steps followed by a signed thin QR retraction. GRADE further projects the gradient onto the horizontal tangent space before applying the same signed thin QR retraction. Table~\ref{tab:update-ablation} reports test nDCG@10 for these three rules, with boldface marking the highest three-seed mean in each row.
For each encoder and scoring function, all three rules use the learning rate, temperature, and selected epoch of the corresponding GRADE configuration in Table~\ref{tab:main64}.
\begin{table}[t]
\caption{Test nDCG@10 for the ablation of update rules on SciFact at $k=64$.}
\label{tab:update-ablation}
\centering
\small
\setlength{\tabcolsep}{2.4pt}
\renewcommand{\arraystretch}{1.14}
\begin{tabular}{llccc}
\hline
\rowcolor{tableheader} Encoder & Score & LinearSGD & \shortstack{Euclidean+QR} & GRADE \\
\hline
\multirow{2}{*}{Qwen3-0.6B}
 & Dot & \sd{0.7648}{0.013} & \sd{0.7989}{0.005} & \textbf{\sd{0.8023}{0.005}} \\
 & Cosine & \sd{0.7740}{0.009} & \sd{0.7514}{0.089} & \textbf{\sd{0.7911}{0.021}} \\
\hline
\multirow{2}{*}{BGE-large}
 & Dot & \sd{0.7914}{0.002} & \textbf{\sd{0.8144}{0.003}} & \sd{0.8143}{0.004} \\
 & Cosine & \sd{0.8134}{0.008} & \sd{0.8178}{0.014} & \textbf{\sd{0.8225}{0.010}} \\
\hline
\multirow{2}{*}{Contriever}
 & Dot & \sd{0.6945}{0.019} & \textbf{\sd{0.7327}{0.004}} & \sd{0.7312}{0.006} \\
 & Cosine & \sd{0.7422}{0.004} & \sd{0.7566}{0.005} & \textbf{\sd{0.7625}{0.008}} \\
\hline
\end{tabular}
\end{table}

\emph{Orthonormal retraction under dot-product scoring.} An unconstrained map $W$ can both select and reweight directions through $WW^\top$. With orthonormal columns, $UU^\top$ instead projects onto the retained subspace without rescaling it. Both QR-based variants, Euclidean+QR and GRADE, improve mean nDCG@10 over LinearSGD on all three encoders, with gains of 0.0229 to 0.0382. Adding the horizontal projection changes the mean by at most 0.0034 and yields comparable dot-product accuracy. Thus, the primary gain in this dot-product ablation comes from enforcing orthonormal updates rather than unconstrained ones.

\emph{Horizontal tangent projection under cosine scoring.} Rotating the orthonormal basis within the retained subspace leaves cosine scores unchanged. The horizontal projection retains only gradient components orthogonal to the current subspace, so the update targets the subspace rather than the choice of basis. Adding the horizontal projection raises mean nDCG@10 over Euclidean+QR on all three encoders. Qwen3-0.6B shows the largest gain, rising from 0.7514 to 0.7911. Its three-seed SD also drops from 0.089 to 0.021.

\subsection{Hyperparameter Sensitivity}
\label{sec:sensitivity}
\label{sec:dotcos}
\begin{figure}[t]
\centering
\includegraphics[width=0.8\columnwidth, trim=1bp 7bp 3bp 3bp,clip]{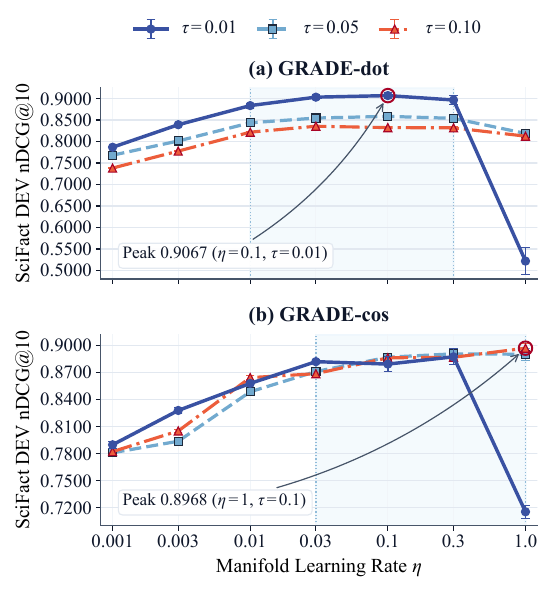}
\caption{Development nDCG@10 across manifold learning rate $\eta$ and temperature $\tau$ on SciFact with Qwen3-0.6B at $k=64$ for (a) GRADE-dot and (b) GRADE-cos.}
\label{fig:sensitivity}
\end{figure}

To analyze the hyperparameter sensitivity of GRADE, we sweep the manifold learning rate $\eta$ and InfoNCE temperature $\tau$ over the grid specified in Section~\ref{sec:impl}. We evaluate GRADE-dot and GRADE-cos on the SciFact DEV split with Qwen3-0.6B at $k=64$. Figure~\ref{fig:sensitivity} reports the resulting three-seed mean DEV nDCG@10, using separate vertical scales for the two panels.

Both variants exhibit broad stability windows across orders of magnitude in $\eta$. When $\eta$ is smaller than 0.01, insufficient adaptation limits retrieval accuracy across all temperatures. Once $\eta$ enters the shaded operating region, performance forms a wide plateau spanning $\eta \in [0.01, 0.3]$ for GRADE-dot and $\eta \in [0.03, 1.0]$ for GRADE-cos. However, the two variants differ markedly in their sensitivity to $\tau$. GRADE-dot shows clear separation across temperatures and favors the lower temperature $\tau=0.01$, reaching its peak of 0.9067 at $\eta=0.1$. By contrast, GRADE-cos achieves similar mean DEV nDCG@10 across the three tested temperatures at learning rates of 0.01, 0.03, 0.1, and 0.3. At the extreme step size $\eta=1.0$, the low temperature $\tau=0.01$ triggers a sharp drop in nDCG@10 for both variants. Raising $\tau$ to 0.05 or 0.10 prevents this instability. Under these moderate temperatures, GRADE-dot declines only slightly at $\eta=1.0$, while GRADE-cos continues improving and reaches its peak of 0.8968 at $\eta=1.0$ and $\tau=0.1$.

\section{Conclusion}
\label{sec:conclusion}
We introduced GRADE, a post-hoc dimensionality reduction framework learning a compact orthonormal basis on the Grassmann manifold without backbone retraining. Across diverse benchmarks and frozen encoders, GRADE outperforms prior compression baselines at compact widths and even surpasses full-dimensional retrieval at moderate dimensions. Under strict retention targets on large-scale benchmarks, it achieves the required accuracy at substantially narrower widths than competing index-building baselines. Across FAISS HNSW and IVFFlat indexes, GRADE cuts peak memory and build time while improving throughput and tail latency. Future work includes combining GRADE with vector quantization to push compression ratios even further.

\bibliographystyle{IEEEtran}
\bibliography{references}

\end{document}